\documentclass[10pt,aps,prd,reprint,twocolumn,nofootinbib,superscriptaddress,notitlepage]{revtex4-2}

\usepackage{soul}
\usepackage[inline]{enumitem}
\usepackage[utf8]{inputenc}
\usepackage[normalem]{ulem}
\usepackage{graphicx}
\usepackage{dcolumn}
\usepackage{bm}
\usepackage{color}
\usepackage[dvipsnames]{xcolor}
\usepackage[
    colorlinks = true,
    linkcolor = BlueViolet,
    anchorcolor = purple,
    citecolor = purple,
    filecolor = purple,
    urlcolor = BlueViolet]{hyperref}
    
\usepackage{url}
\usepackage{xspace}
\usepackage{slashed}
\usepackage{multirow,bigstrut}
\usepackage{mathrsfs} 
\usepackage{relsize,amsmath}
\usepackage[geometry]{ifsym}
\usepackage{amssymb}
\usepackage{pifont}
\usepackage{physics}

\usepackage{cleveref}

\usepackage{rotating}
\usepackage{ragged2e}

\usepackage{fontawesome} 
\definecolor{blue-violet}{rgb}{0.33, 0.17, 0.89}

\newcommand{\orcid}[1]{\href{https://orcid.org/#1}{#1}}

\newcommand{\ord}[1]{\mathcal{O}{(#1)}}
\newcommand{\beq}{\begin{equation}}
\newcommand{\eeq}{\end{equation}}
\newcommand{\e}[1]{\times10^{#1}}

\newcounter{CommentCount}
\definecolor{MH}{rgb}{0.0,0.6,9}
\definecolor{palatinate}{rgb}{0.494, 0.192, 0.482}

\definecolor{teal}{HTML}{008080}

\usepackage{siunitx}

\DeclareSIUnit \s {\second}
\DeclareSIUnit \ns {\nano\second}
\DeclareSIUnit \mus {\micro\second}
\DeclareSIUnit \ms {\milli\second}
\DeclareSIUnit \MB {\mega\byte}
\DeclareSIUnit \GB {\giga\byte}
\DeclareSIUnit \TB {\tera\byte}
\DeclareSIUnit \PB {\peta\byte}
\DeclareSIUnit \Mbps {\mega\bit/\s}
\DeclareSIUnit \Gbps {\giga\bit/\s}
\DeclareSIUnit \Tbps {\tera\bit/\s}
\DeclareSIUnit \Pbps {\peta\bit/\s}
\DeclareSIUnit \kton {\kilo\tonne} 
\DeclareSIUnit \kt {\kilo\tonne}
\DeclareSIUnit \Mt {\mega\tonne}
\DeclareSIUnit \eV {\electronvolt}
\DeclareSIUnit \keV {\kilo\electronvolt}
\DeclareSIUnit \MeV {\mega\electronvolt}
\DeclareSIUnit \GeV {\giga\electronvolt}
\DeclareSIUnit \TeV {\tera\electronvolt}
\DeclareSIUnit \PeV {\peta\electronvolt}
\DeclareSIUnit \EeV {\exa\electronvolt}
\DeclareSIUnit \m {\meter}
\DeclareSIUnit \cm {\centi\meter}
\DeclareSIUnit \in {\inchcommand}
\DeclareSIUnit \km {\kilo\meter}
\DeclareSIUnit \kV {\kilo\volt}
\DeclareSIUnit \kW {\kilo\watt}
\DeclareSIUnit \MW {\mega\watt}
\DeclareSIUnit \MHz {\mega\hertz}
\DeclareSIUnit \mrad {\milli\radian}
\DeclareSIUnit \year {years}
\DeclareSIUnit \POT {POT}
\DeclareSIUnit \sig {$\sigma$}
\DeclareSIUnit\parsec{pc}
\DeclareSIUnit\lightyear{ly}
\DeclareSIUnit\foot{ft}
\DeclareSIUnit\ft{ft}
\DeclareSIUnit \ppb{ppb}
\DeclareSIUnit \ppt{ppt}
\DeclareSIUnit \samples{S}
\DeclareSIUnit \pe{PE}
\DeclareSIUnit \T{T}

\newcommand{\enu}{\E_\enu}

\begin{document}

\title{Signals of Muonphilic Pseudo-Scalar ``Ash Cloud'' after a Core Collapse Supernova}

\author{Hooman Davoudiasl}
\email{hooman@bnl.gov}
\thanks{\orcid{0000-0003-3484-911X}}

\author{Peter B.~Denton}
\email{pdenton@bnl.gov}
\thanks{\orcid{0000-0002-5209-872X}}

\affiliation{High Energy Theory Group, Physics Division, Brookhaven National Laboratory, Upton, NY 11973, USA}

\author{Jaime Hoefken Zink}
\email{jaime.hoefkenzink@ncbj.gov.pl}
\thanks{\orcid{0000-0002-4086-2030}}
\affiliation{National Centre for Nuclear Research, Pasteura 7, Warsaw, PL-02-093, Poland}

\date{\today}

\begin{abstract}
New physics in the MeV to GeV range is generally expected to play a role in the dynamics of core-collapse supernova (CCSN).
While typical searches often consider effects of over-cooling the CCSN through emission into the dark sector, we focus on the gravitationally bound cloud of ``ash'' composed of new physics particles produced in the CCSN, which then remain around the remnant neutron star (NS).
The ash cloud may either reheat the NS later or decay to photons giving a gamma ray signal.
We calculate the distribution of particles in this cloud after a CCSN and track their behavior using general relativity.
As a concrete example, we focus on an axion-like particle (ALP) scenario that couples to muons.
The ALP ash can scatter or decay inside the NS or decay outside the NS and we compare these signals to measured temperatures and sub-GeV gamma rays in young and close-by NSs.  These signals can in principle probe couplings orders of magnitude below the existing bounds, assuming suitable NS targets can be detected and characterized with sufficient accuracy through observations. We find that the gamma ray signal of the ALP ash cloud is generally too small to provide constraints, with foreseeable observational data.  However, for certain models of CCSN, our heating mechanism together with current NS data provide bounds $\sim 4$ orders of magnitude below prior limit, over a limited region of parameter space, demonstrating the potential power of our method.  
\end{abstract}

\maketitle

\section{Introduction}

The Standard Model (SM) of particle physics precisely describes a large number of processes at the microscopic level and has passed numerous tests over the last few decades.  Yet, it is widely believed that we are missing essential fundamental  ingredients that are needed for a more complete explanation of observed phenomena.  Of these, firm evidence for a substance of unknown identity and origin which dominates the matter content of the Universe, {\it i.e.} dark matter, is perhaps the most striking shortcoming of the SM.  Other questions, such as the mechanism that generates neutrino masses also remain unsettled within the current theoretical framework and call for additional physics.  There are also conceptual questions, such as how to reconcile quantum mechanics and gravity, which is widely believed to require a more fundamental theory of Nature with a much richer structure. 

While the above questions provide well-grounded motivation to search for new physics, the dearth of experimental guidance leaves too many directions to follow.  At the same time, since the discovery of the Higgs boson at the LHC, no hint of the models that were considered theoretically motivated have been detected, increasingly calling into question the merits of long-standing  principles that shaped theory and model building.  Given this state of affairs, there has been a move towards bottom-up model building and a more open attitude towards probing phenomenological possibilities that may not neatly fit within any overarching theoretical  construct.  One could argue that this approach is warranted at this juncture, where empirical clues are scarce or unclear and no compelling new framework stands out as a guide.

\begin{figure}
    \centering
    \includegraphics[width=0.99\linewidth]{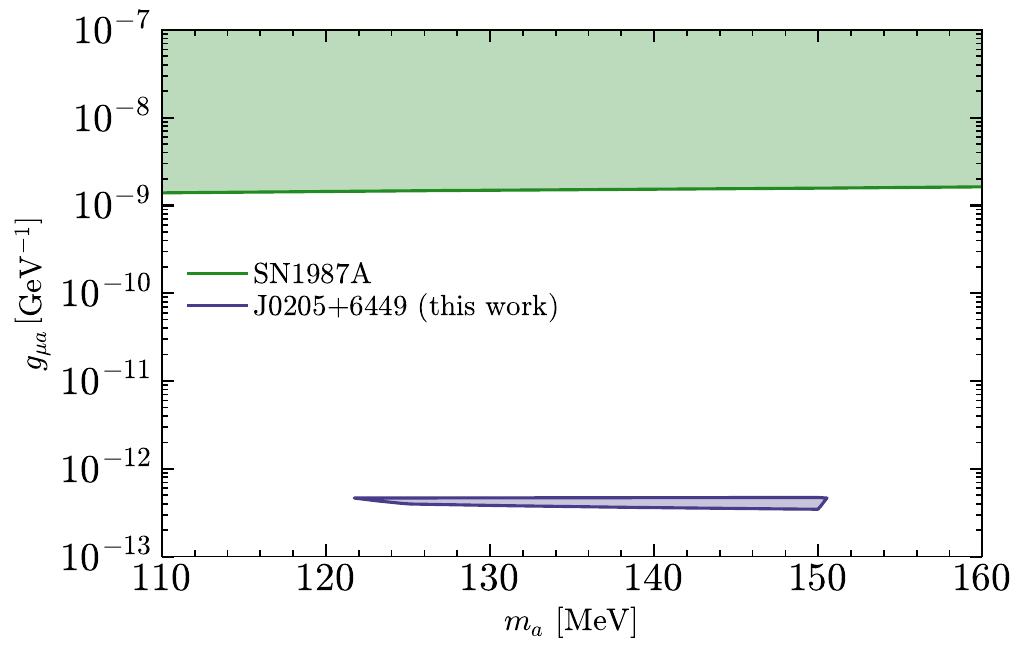}
    \caption{ 
    Excluded  values of $g_{\mu a}$ as a function of ALP mass.  The green shaded region 
    at the top of the plot, adopted from Ref.~\cite{Croon:2020lrf}, is derived from SN1987A  cooling considerations using optimistic CCSN assumptions.
    The narrow region at the bottom is obtained assuming the LS 220 20.0 CCSN model and the data on PSR J0205+6449 using the ash cloud heating mechanism (this work).}
    \label{fig:limits}
\end{figure}

In this work, we adopt the above phenomenological attitude and consider the possibility that a sub-GeV pseudo-scalar could be present in the spectrum of physical states and dominantly couple to muons.  Such a particle can be
constrained in many ways, however, the presence of a large reservoir of muons in a core collapse supernova (CCSN) \cite{Brust:2013ova} and its eventual neutron star (NS) remnant \cite{Sedrakian:2006mq} allows these astrophysical environments to provide stringent bounds on the assumed interactions \cite{Bollig:2020xdr,Croon:2020lrf,Fiorillo:2026wso}.

In what follows, we will propose new phenomenological handles based on observations of NSs that could be sensitive to couplings many orders of magnitude lower than current bounds for pseudo-scalars with mass $\sim \ord{\rm 100~MeV}$.  Our proposals rely on the possibility that a population of the bosons produced during the CCSN would be gravitationally bound to the NS after the CCSN. Then, we  consider later times when the NS and boson ``ash'' cloud reach a steady state. The NS crossing fraction of this population will be reabsorbed by the muon content of the star over time and reheat it, possibly to discernible levels.  Alternatively, that population may also decay with a sufficiently long lifetime, through the muon-loop-induced coupling of the pseudo-scalar to photons, into detectable gamma rays. 
This is a compelling scenario due to its minimality: the physical processes that lead to the potentially observable signatures of the ALPs in conjunction with the NS are the same processes that produced the ALPs from the CCSN in the first place.

We will show below that, with our approach,  current NS data already disfavor a small range of ALP muon couplings more than $\sim 4$ orders of magnitude below those from existing supernova cooling considerations, for certain models of CCSN explosion; see Fig.~\ref{fig:limits}.  The constraints obtained here are over a limited but non-trivial range of parameters and serve to illustrate the potential power of our proposed approach.  These bounds can, in principle, become stronger if new NSs with suitable parameters are observed, or in case better estimates of the current NS parameters lead to revised properties such as age or temperature.

As will be illustrated later in this work, our second proposed signal, the gamma rays from the ash cloud decay mentioned above,  does not seem likely to provide any viable constraints on the parameter space of our underlying model, at the present time.

Previously, a scenario involving Kaluza-Klein gravitons produced in CCSN remaining gravitationally bound to NSs was considered Refs.~\cite{Hannestad:2001xi,Hannestad:2003yd}.
In addition to the model differences, that scenario also only computed radial trajectories, does not include general relativity, and used a simplified interior of the NS.  Our work goes beyond such simplifications for the muon-philic pseudo-scalar model we consider.
Recently, Ref.~\cite{Bose:2026krk} considered axions produced in a CCSN near a NS reheating the NS via decay to photons.
Our reheating scenario differs from this one in that we leverage the same interaction to reheat the NS as to produce the axion in the first place, as well as a separate gamma ray signal at the Earth.
This keeps the model building extremely minimal.

We end this introduction by noting that pseudo-scalars are ubiquitous features of many physics models, where they emerge as Goldstone modes associated with the spontaneous breaking of global symmetries.  The pions of the SM strong interactions are well known examples, emerging from the spontaneous breaking of an approximate non-Abelian chiral symmetry, corresponding to the smallness of the up and down quark masses.  In extensions of the SM, the Peccei-Quinn (PQ) axion \cite{Peccei:1977hh,Peccei:1977ur,Weinberg:1977ma,Wilczek:1977pj} is an extensively studied example.  The PQ axion is typically an ultralight boson associated with a broken $U(1)$ symmetry which has an anomaly under the SM strong interactions.  One may also generally expect that such bosons arise in the context of fundamental theories of quantum gravity (see, for example, Ref.~\cite{Svrcek:2006yi}). Hence, the main ingredient of the simple model we consider can be present in a wide variety of settings, making it of broad interest.             

\section{ALP Dynamics}
In our minimal scenario, we only assume a coupling between the ALP $a$ and the muon $\mu$, given by 
\beq
g_{a\mu}\,\partial_\alpha a \, \bar\mu \,\gamma^\alpha \gamma_5\, \mu = - 2 i g_{a\mu}\, m_\mu \, a \, \bar\mu \, \gamma_5\, \mu\,.
\label{a-mu-mu}
\eeq
In the above, $g_{a\mu}$ is the coupling of the ALP to muons, with mass dimension $-1$, and $m_\mu \approx 105.7$~MeV is the muon mass.  We note that for tree-level processes of interest in our work, the two interactions in Eq.~(\ref{a-mu-mu}) are equivalent.  Thus, we can use the simpler form on the right-hand side in what follows. 

In the regime where the ALP mass $m_a$ satisfies $m_a < 2 m_\mu$, the width of $a$ is set by its decay into photons 
\beq
\Gamma(a\to \gamma\gamma) = \frac{\alpha^2}{64\pi^3}\,g_{a\mu}^2
m_a^3\,|A(\tau)|^2,
\label{Gamma}
\eeq
where, $\tau=m_a^2/(4m_\mu^2)$ and for $m_a \leq 2 m_\mu$, we have (see, for example, Ref.~\cite{Djouadi:1993ji}) 
\beq
A(\tau) = \frac{2}{\tau}\,\arcsin^2(\sqrt{\tau})\,.
\label{A}
\eeq
In the above, $\alpha\approx 1/137$ is the electromagnetic fine structure constant.  The lifetime of the ALP would then be given by $\tau_a = 1/\Gamma(a\to \gamma\gamma)$.  In what follows, we are interested in lifetimes that are significantly larger than the ALP absorption time scale in the neutron star (several hundred years or more).

The production of ALPs takes place through the interaction: $\mu (k_\mu) + \gamma (k_\gamma) \to \mu (p_\mu) + a (p_a)$. There are two diagrams that contribute to this process. After averaging over initial and summing over final polarizations and spins and considering a thermal massive photon with mass, $m_\gamma$, we get

\begin{widetext}
\begin{equation}
\begin{split}
\langle \left|\mathcal{M}\right|^2 \rangle = \frac{8}{3} \pi  \alpha  g_{\text{a$\mu $}}^2 m_{\mu }^2 &\Bigg(-\frac{4 \left(2 m_{\gamma }^4+7 m_{\mu }^4+m_{\gamma }^2 \left(7 m_{\mu }^2-3 s-4 t\right)-2 m_{\mu }^2 (4 s+3 t)+s^2+2 s t+2 t^2\right)}{\left(m_{\mu }^2-s\right) \left(m_{\mu }^2-u\right)} \\&\hspace{0.8cm}+\frac{-4
   m_{\gamma }^4-44 m_{\mu }^4+4 m_{\gamma }^2 \left(-6 m_{\mu }^2+3 s+t\right)+4 m_{\mu }^2 (11 s+4 t)-8 s (s+t)}{\left(m_{\mu }^2-s\right){}^2} \\&\hspace{2.4cm}-\frac{4 \left(m_{\gamma }^2+2 m_{\mu }^2\right) \left(m_{\gamma }^2+m_{\mu }^2-s-t\right)}{\left(m_{\mu
   }^2-u\right){}^2}+\frac{4 u \left(m_{\gamma }^2+3 m_{\mu }^2-s\right)}{\left(m_{\mu }^2-s\right){}^2}\Bigg)\,.
\end{split}
\end{equation}
\end{widetext}
where $s \equiv \left( k_\mu + k_\gamma \right)^2$, $t \equiv \left( k_\mu - p_\mu \right)^2$, and  $u \equiv \left( k_\mu - p_a \right)^2$ are the Mandelstam variables. To compute the photon thermal mass in a supernova, we use Eq.~(3.9) in \cite{Ferreira:2022xlw}, where it is taken approximately to be the plasma frequency, $\omega_p$, which takes the following form in a supernova
\begin{equation}
m_\gamma = \omega_p \approx 16.3 \, \mathrm{MeV} \times Y_e^{1/3} \left( \frac{\rho}{10^{14} \, \mathrm{g \, cm}^{-3}} \right)^{1/3}\,,
\end{equation}
where $Y_e$ is the electron fraction and $\rho$ is the density. For the models we are using, these masses are between $\sim 1$ and $\sim 20$ MeV.

When the ALPs pass back through the NS that is formed after the CCSN, they can interact with the muons in the star, $\mu (k_\mu) + a (p_a) \to \gamma (k_\gamma) + \mu (p_\mu)$. The amplitude in this case is,
\begin{widetext}
\begin{equation}
\begin{split}
\langle \left|\mathcal{M}\right|^2 \rangle = 8 \pi  \alpha  g_{\text{a$\mu $}}^2 m_{\mu }^2 \Bigg(-&\frac{4 \left(2 m_{\gamma }^4+7 m_{\mu }^4+m_{\gamma }^2 \left(7 m_{\mu }^2-3 s-4 t\right)-2 m_{\mu }^2 (4 s+3 t)+s^2+2 s t+2 t^2\right)}{\left(m_{\mu }^2-s\right) \left(m_{\mu }^2-u\right)} \\&+\frac{-4 m_{\gamma
   }^4-44 m_{\mu }^4+4 m_{\gamma }^2 \left(-6 m_{\mu }^2+3 s+t\right)+4 m_{\mu }^2 (11 s+4 t)-8 s (s+t)}{\left(m_{\mu }^2-s\right){}^2} \\&-\frac{4 \left(m_{\gamma }^2+2 m_{\mu }^2\right) \left(m_{\gamma }^2+m_{\mu }^2-s-t\right)}{\left(m_{\mu
   }^2-u\right){}^2}+\frac{4 u \left(m_{\gamma }^2+3 m_{\mu }^2-s\right)}{\left(m_{\mu }^2-s\right){}^2}\Bigg)\,,
\end{split}
\end{equation}
\end{widetext}
where now the photon produced is massive due to the high chemical potential of the electron, muon and proton. Inside a NS, we can approximate the effective mass of a photon as the plasma frequency, $\omega_p$~\cite{Braaten:1993jw}, which is,
\begin{equation}
\begin{split}
m^2_\gamma \approx \omega_p^2 \approx \frac{e^2}{3 \pi^2} \left( \mu_e^2 + \frac{\left( \mu_\mu^2 - m_\mu^2 \right)^{3/2}}{\mu_\mu} + 3 \pi^2 \frac{n_p}{m_p^*} \right)\,,
\end{split}    
\end{equation}
where the subscripts $e, \mu, p$ stand for electron, muon and proton, $\mu_k$ and $m_k$ are the chemical potential and mass of $k$ and $e$ is the electromagnetic coupling.  Here, $m_p^*$ refers to the effective mass of the proton, since strong interactions can modify its standard mass. We have also considered an additive approximation for the contribution of each particle species~\cite{Wang:2021ebh}.
In the center of the NS this is $m_\gamma\sim14$ MeV which decreases to $m_\gamma\sim12$ MeV across the region of interest, where we still have muons.

\section{Heating of the neutron star}
\begin{figure}
\centering
\includegraphics[width=0.99\linewidth]{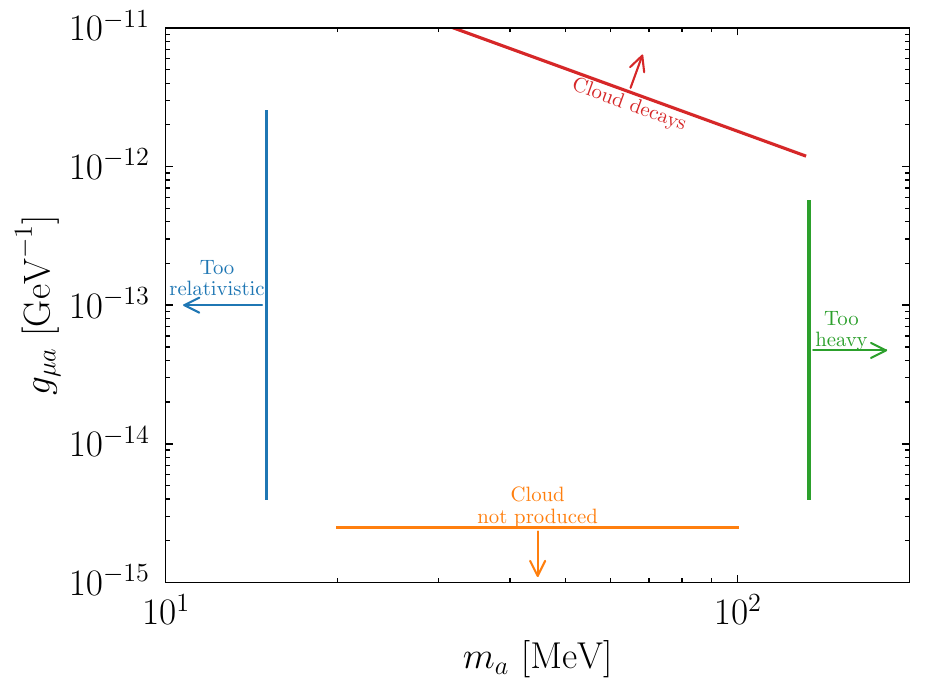}
\caption{A rough schematic of the role of some of the effects relevant for reheating of a NS from the ALP ash cloud of a CCSN.
High mass ALPs are not efficiently produced in a CCSN and low mass ALPs do not have a significant non-relativistic population.
Small couplings suppress production.
If the coupling or the mass is large then the ALP ash cloud decays away too fast for the effect to be detected.}
\label{fig:schematic}
\end{figure}

In order to reheat the NS, the cloud of ash must have formed with enough low momentum ALPs that then must live long enough to deposit their energy on timescales of kyrs or longer.
We sketch their overall behavior in fig.~\ref{fig:schematic} before performing the detailed calculations below.
For ALP masses too light the majority of the ALPs produced in the CCSN escape to infinity, while for masses too heavy they are not significantly produced in the CCSN.
(For masses $>2m_\mu$ the lifetime of the ALP ash cloud is vastly shorter.)
For small couplings the cloud is not produced at a significant enough rate to reheat the NS, and for larger masses and couplings the cloud decays away too fast.
This schematic does not include all effects including the actual scattering in the NS which increases with coupling and has a nontrivial dependence on the ALP mass, but generally describes why we expect the relevant parameter space to be a closed region.

\subsection{Geodesic equations of the ALPs}

Once we have a flux of ALPs, we can characterize an ALP from that flux in terms of: $\mathcal{E} \equiv E_a^\mathrm{loc} \times \sqrt{g_{tt}} \, / \, m_a$ and $\mathbb{L} \equiv r^2 \, d\phi / d\tau$, where $E_a^\mathrm{loc}$ is the local energy at the position of production of the ALP, $m_a$ its mass and $g_{tt}$ the magnitude of the temporal metric element at the position of production.

We consider the metric of the NS and its surrounding space to be:
\begin{equation}
\begin{split}
ds^2 = -g_{tt} \, dt^2 + g_{rr} \, dr^2 + r^2 \, d\Omega^2 \,,
\end{split}
\end{equation}
where $g_{tt}$ and $g_{rr}$ are functions of $r$ and, as we can see, we are defining $g_{tt}$ with a negative sign, so that this quantity is always positive.
The geodesic equations for an ALP with parameters $\mathcal{E}$ and $\mathbb{L}$ can be easily solved by restricting the motion to the equatorial plane, which we identify with $\theta = \pi/2$, and they take the form,
\begin{equation}
\label{eq:geodesics}
\begin{split}
\frac{dt}{d\tau} &= u^t = \frac{\mathcal{E}}{g_{tt}}\,,\\
\frac{dr}{d\tau} &= u^r = \pm\sqrt{\frac{\mathcal{E}^2}{g_{tt} g_{rr}} - \frac{1}{g_{rr}} \left( 1 + \frac{\mathbb{L}^2}{r^2} \right)}\,,\\
\frac{d\phi}{d\tau} &= u^\phi = \frac{\mathbb{L}}{r^2}\,,\\
\frac{d\theta}{d\tau} &= u^\theta = 0\,,
\end{split}
\end{equation}
where $\tau$ is the affine parameter of the equations and represents the proper time of the ALP, and the sign $\pm$ in the equation for the radial evolution depends whether the ALP is heading towards the star ($-$) or away from it ($+$). The initial conditions of the equations have to be found from the production of the ALPs.

\begin{figure}
    \centering
    \includegraphics[width=0.99\linewidth]{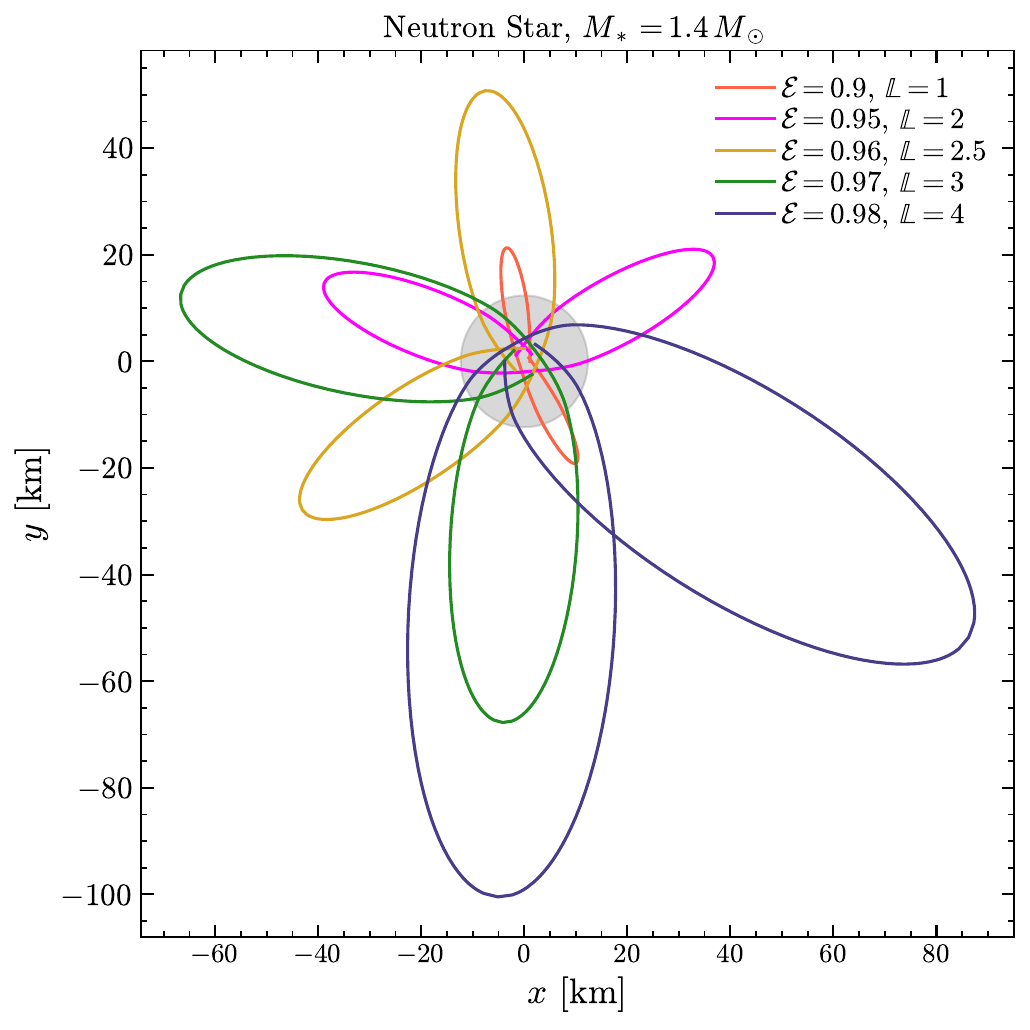}
    \caption{Trajectories of ALPs around a $1.4 \, M_\odot$ NS. One trajectory is completely defined by the energy per mass far from the star, $\mathcal{E}$, and the angular momentum per mass, $\mathbb{L}$, of the ALP. Each trajectory is shown for two orbits, where one orbit is defined by $r = r_\mathrm{min}$ to $r = r_\mathrm{max}$ and back to $r = r_\mathrm{min}$. The trajectories are not closed due to precession.}
    \label{fig:geodesics}
\end{figure}

For an ALP that can escape the volume of the NS in its orbit, the maximum radius it reaches is found by solving $\frac{dr}{d\tau} = 0$ and by considering a Schwarzschild metric, so that $g_{tt} = g_{rr}^{-1} = 1 - r_s / r$, where $r_s \equiv 2 \, G \, M_*$ is the Schwarzschild radius. This produces a cubic equation that can easily be solved:
\begin{equation}
\label{eq:rmax}
\left(\mathcal{E}^2 - 1\right) \, r_\mathrm{max}^3 + r_s \, r_\mathrm{max}^2 - \mathbb{L}^2 \, r_\mathrm{max} + \mathbb{L}^2 \, r_s = 0\,.
\end{equation}

The solution for the maximum radius is,
\begin{equation}
\label{eq:rmax_solution}
\begin{split}
r_\mathrm{max} = \frac{r_s + 2 \, S \sin \left( \frac{1}{3} \cos^{-1} \left[ \frac{A}{2 \, S^3}\right] \right)}{3 \left( 1 - \mathcal{E}^2 \right)}\,,
\end{split}
\end{equation}
where:
\begin{equation}
\label{eq:rmax_defs}
\begin{split}
S &\equiv \sqrt{r_s^2 - 3 \, \mathbb{L}^2 \left( 1 - \mathcal{E}^2 \right)}\,,\\
A &\equiv 2 \, r_s^3 + 9 \, \mathbb{L}^2 \, r_s \left( 2 - 5 \, \mathcal{E}^2 + 3 \, \mathcal{E}^4 \right)\,.
\end{split}
\end{equation}

In the vicinity of a black hole instead of a star, this equation needs three real solutions, so that the two largest ones, $r_\mathrm{min}$ and $r_\mathrm{max}$, are the radial bounds of the orbit: $r_s < r_\mathrm{min} \le r \le r_\mathrm{max}$. In our case, for trapped ALPs that can escape the volume of the star, Eq.~\ref{eq:rmax} must have just one real solution, $r_\mathrm{max}$, larger than the NS radius. We can see the solution for some ALPs orbiting a $1.4 \, M_\odot$ NS in Fig.~\ref{fig:geodesics}. We can see that relativistic effects generate a precession of the orbits.

We also need to track the proper time of the ALP in terms of its radial position. When we integrate $\frac{dr}{d\tau}$ in $r$, the sign is positive if $r$ increases and negative if it decreases. Therefore, we can always use the positive sign if the limits of integration are increasing:
\begin{equation}
\label{eq:tau_in_r}
\tau (r) = \int_{r_0}^{r} dr' \frac{\sqrt{g_{rr} (r')}}{\sqrt{\frac{\mathcal{E}^2}{g_{tt} (r')} -  1 - \frac{\mathbb{L}^2}{r^{\prime 2}} }}\,,
\end{equation}
where $r_0$ is the position of the ALP when we start measuring its proper time. The proper time of a whole loop is:
\begin{equation}
\label{eq:tau_loop}
\tau_\mathrm{loop} = 2 \times\int_{r_\mathrm{min}}^{r_\mathrm{max}} dr' \frac{\sqrt{g_{rr} (r')}}{\sqrt{\frac{\mathcal{E}^2}{g_{tt} (r')} -  1 - \frac{\mathbb{L}^2}{r^{\prime 2}} }}\,,
\end{equation}
where $r_\mathrm{max}$ was already defined and $r_\mathrm{min}$ is the minimum radius inside the star. This quantity can be found by solving $\frac{dr}{d\tau} = 0$ inside the star:
\begin{equation}
\label{eq:rmin}
\mathcal{E}^2\frac{r_\mathrm{min}^{ 2}}{g_{tt} (r_\mathrm{min})} -  r_\mathrm{min}^{ 2} - \mathbb{L}^2 = 0\,.
\end{equation}
The expressions for $g_{tt}$ inside the star are purely numerical, so there is no analytical solution for this equation. The proper times spent in and out of the star in a loop are,
\begin{equation}
\tau_\mathrm{in} = 2 \times\int_{r_\mathrm{min}}^{R_*} dr' \frac{\sqrt{g_{rr} (r')}}{\sqrt{\frac{\mathcal{E}^2}{g_{tt} (r')} -  1 - \frac{\mathbb{L}^2}{r^{\prime 2}} }}\,,
\end{equation}
and,
\begin{equation}
\tau_\mathrm{out} = 2 \times\int_{R_*}^{r_\mathrm{max}} dr' \frac{\sqrt{g_{rr} (r')}}{\sqrt{\frac{\mathcal{E}^2}{g_{tt} (r')} -  1 - \frac{\mathbb{L}^2}{r^{\prime 2}} }}\,.
\end{equation}

\begin{figure}
    \centering
    \includegraphics[width=0.99\linewidth]{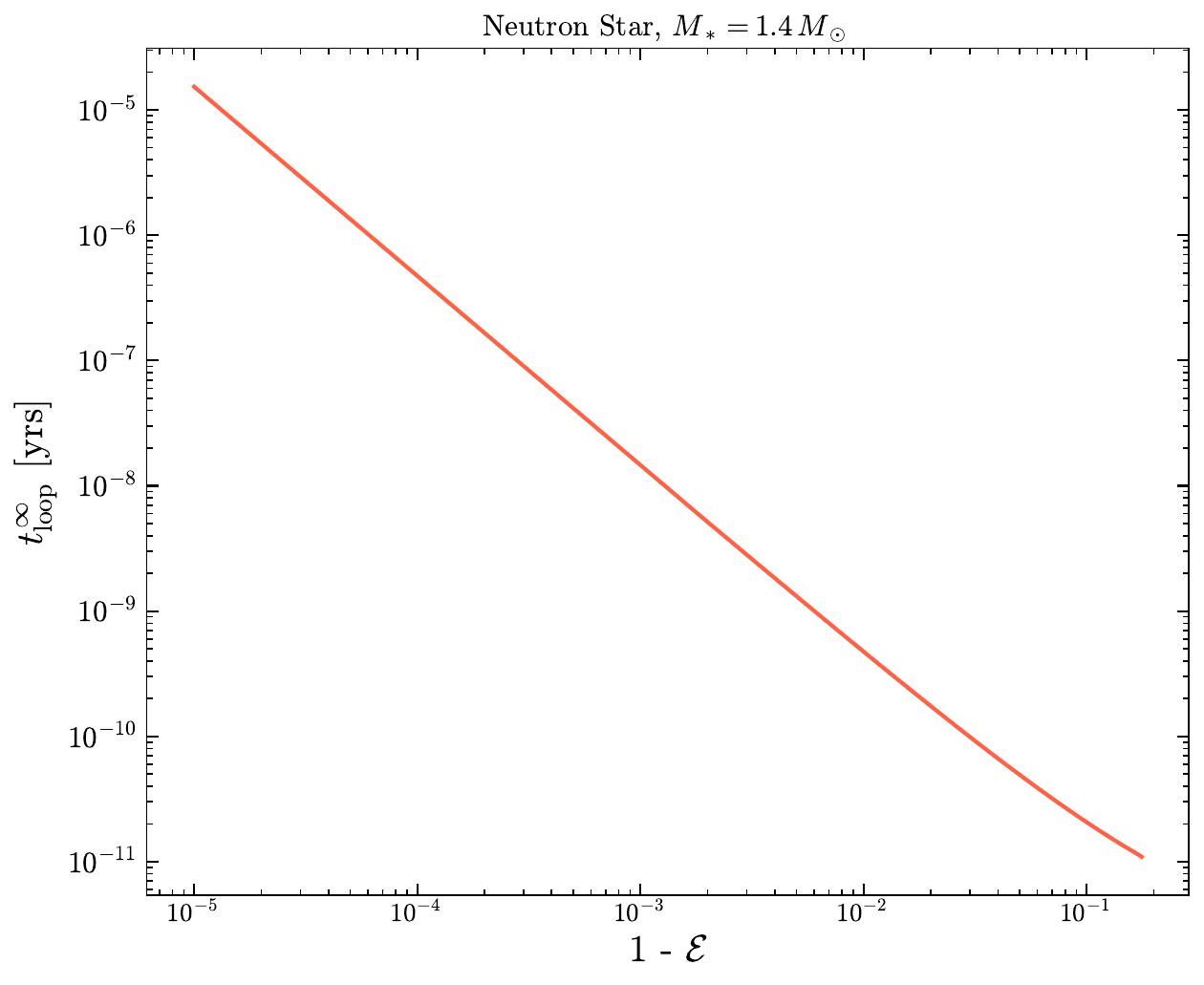}
    \caption{Time for each loop in years performed by the ALPs when orbiting a NS of mass, $1.4 \, M_\odot$. The time is measured far from the star and it is shown as a function of the energy per mass of the ALP far from the star, $\mathcal{E}$. The loops are defined in terms of the radial position, which does not imply a $2\,\pi$ loop around the center of the star.}
    \label{fig:tinf_loop}
\end{figure}

We also need the time it takes the ALP to do a loop for an observer far from the star. The local time of this observer, $t^\infty$, coincides with the $t$ coordinate in the geodesic equations, so that we have: $dt = (dt/dr) \, dr = (dt / d\tau)(d\tau/dr) \, dr$. Therefore:
\begin{equation}
t^\infty_\mathrm{loop} = 2 \, \mathcal{E} \times\int_{r_\mathrm{min}}^{r_\mathrm{max}} dr' \frac{\sqrt{g_{rr} (r')}}{g_{tt} (r')}\frac{1}{\sqrt{\frac{\mathcal{E}^2}{g_{tt} (r')} -  1 - \frac{\mathbb{L}^2}{r^{\prime 2}} }}\,.
\end{equation}
We find that there is negligible dependence on the angular momentum per mass, $\mathbb{L}$.
In principle, this quantity depends on both $\mathcal{E}$ and $\mathbb{L}$, however the dependence on $\mathbb{L}$ is negligible.
We show the relationship between the time for one loop and $\mathbb{E}$ in Fig.~\ref{fig:tinf_loop}.
This completes the calculation of the trajectory of ALPs in the cloud.
We now address the interaction rate of the ALPs while they are inside the NS.

%

\subsection{Probability of ALP - NS interaction}

Given the differential cross section $d\sigma / d\Pi$ of an ALP to interact with some particle(s) in the NS, with respect to some parameter space variables $\Pi$, we can compute the probability of an interaction to happen by calculating the interaction rate, $\Omega^-$. This quantity represents the probability rate of interaction in the local frame of the star, where the interaction takes place. The probability of not interacting after going through the geodesic $\mathcal{C}$ inside the star is $\eta = \exp \left(- \int dt \ \Omega^- \right)$, where $t$ is measured in the local frame in which the interaction takes place. Therefore, the probability of interacting would be $1 - \eta$ and,
\begin{equation}
\begin{split}
\int dt \, \Omega^- = \int_\mathcal{C} dr' \frac{\sqrt{g_{rr} (r')}}{g_{tt} (r')}\frac{\mathcal{E}}{\sqrt{\frac{\mathcal{E}^2}{g_{tt} (r')} -  1 - \frac{\mathbb{L}^2}{r^{\prime 2}} }} \, \Omega^- \,.
\end{split}
\end{equation}

The computation of $\Omega^-$ is similar to what has been done for capture rate of DM in neutron stars. Let's consider the following process for the ALP,
\begin{equation}
a \left( k_1, m_a \right) + T \left( p_1, m_T \right) \to P_1 \left( k_2, m_1  \right) + P_2 \left( p_2, m_2 \right)\,,
\end{equation}
where $T$ is any target particle of the star and the products of the interaction are $P_i$. We will work in the NS frame, where $T$ is not necessarily at rest, since it has a Fermi-Dirac distribution, and the CM frame too. The notation for the energies in the NS frame will be $E_{p_i/k_i}$, while for the magnitude of the $3$-momenta, $p_{p_i/k_i}$.

We determine the interaction rate for halo DM as the probability per time of having an interaction in the star. We need to perform an integral over the velocity distribution of the targets. In the case of halo DM, it takes the form \cite{Bell:2020jou, Davoudiasl:2025vpe},
\begin{equation}
\begin{split}
\Omega^- =\int d\Pi \frac{d\sigma}{d\Pi} \left|\vec{w} - \vec{u}_T\right| n_T f_{\text{MB}}(u_T)d^3u_T\,,
\end{split}
\end{equation}
where $w$ is the velocity of the DM at the moment of the interaction, $u_T$ the velocity of the target far from the star, and $f_{\text{MB}}(u_T)$, the Maxwell-Boltzmann distribution of velocities for the targets. Since we are in a NS, we will no longer consider this kind of distribution, but rather a Fermi-Dirac one. This translates into the following transformation,
\begin{equation}
\begin{split}
n_T f_{\text{MB}} \left(u_T\right) d^3u_T &\to d^3p_{p_1}\frac{g_s}{(2\pi )^3} n_F \left(E_{p_1} \right)\,, \\&= \frac{p_{p_1} E_{p_1} dE_{p_1} d\cos \theta_{\text{uw}}}{2\pi ^2}n_F \left(E_{p_1} \right)\,,
\end{split}
\end{equation}
where $\theta_{\text{uw}}$ is the angle between the trajectories of the ALP and the incoming target, and $n_F (E)$ is the Fermi-Dirac distribution for a fermion of energy $E$ measured at the temperature of the star. It can be shown that,
\begin{equation}
\begin{split}
\left|\frac{d\cos\theta_{\text{uw}}}{ds}\right| = \frac{1}{2p_{p_1} p_{k_1}} = \frac{1}{2p_{p_1} m_a \sqrt{\frac{\mathcal{E}^2}{g_{tt} (r')} - 1}}\,,
\end{split}
\end{equation}
where $s$ is the Mandelstam variable and we have computed the momentum of the ALP $p_{k_1}$ for a random position $r'$. This Jacobian will be used to turn the integration in $\cos\theta_{\text{uw}}$ to an integration in $s$.

Following the literature, $\frac{d\sigma}{d\Pi} \left|\vec{w} - \vec{u}_T\right|$ will be now computed in the CM frame. In this frame, the energy of the ALP is: $\left(s-m_T^2+m_a^2\right)/(2 \sqrt{s})$. We also find that,
\begin{equation}
\begin{split}
\left|\vec{w} - \vec{u}_T\right| &= \frac{2s\sqrt{s^2-2\left(m_a^2+m_T^2\right)s+\left(m_a^2-m_T^2\right){}^2}}{s^2-\left(m_T^2-m_a^2\right){}^2}\,,\\
&\equiv \frac{2s \, g_s (m_a, m_T)}{\beta_s (m_a, m_T)}\,.
\end{split}
\end{equation}
We can also rewrite the differential cross section as: $d\Pi \frac{d\sigma}{d\Pi} = dt \frac{d\sigma}{d \cos \theta_\mathrm{cm}} \frac{d \cos \theta_\mathrm{cm}}{dt}$. The last factor is,
\begin{equation}
\begin{split}
\frac{d \cos \theta_\mathrm{cm}}{dt} &= \frac{2s}{\sqrt{s^2-2s\left(m_T^2+m_a^2\right)+\left(m_T^2-m_a^2\right){}^2}} \\ & \ \ \times \frac{1}{\sqrt{s^2-2s\left(m_1^2+m_2^2\right)+\left(m_1^2-m_2^2\right){}^2}}\,\\
&\equiv \frac{2s}{g_s (m_a, m_T) \, g_s (m_1, m_2)}\,.
\end{split}
\end{equation}

We also know that the differential cross section takes the form,
\begin{equation}
\begin{split}
\frac{d \sigma}{d \cos \theta_\mathrm{cm}} &= \frac{\langle \mathcal{M}^2 \rangle}{32 \pi \, s} \times \frac{g_s(m_1, m_2)}{g_s(m_a, m_T)}\,,
\end{split}
\end{equation}
where the function $g_s (m_\alpha, m_\beta)$ was defined above. To account for the number density coming from the equation of state of the star and not just from a Fermi - Dirac distribution~\cite{Bell:2020jou}, we add the factor $\zeta \equiv n_T / n_\mathrm{free}$, such that $n_\mathrm{free} = \left( \mu_T (2 m_T + \mu_T) \right)^{3/2} / (3 \pi^2)$, where $\mu_T$ is the chemical potential of the target. Putting everything together, we have a final expression for the interaction rate:
\begin{equation}
\begin{split}
\Omega^- (r) ={} &\frac{n_T (r)}{32 \pi^3 \, m_a \, n_\mathrm{free}} \times \frac{1}{\sqrt{\frac{\mathcal{E}^2}{g_{tt}} - 1}} \\ &\times\int dE_{p_1} \, ds \, dt \frac{\langle \mathcal{M}^2 \rangle}{g_s (m_a, m_T)} \frac{s \, E_{p_1}}{\beta_s (m_a, m_T)} \\ &\times n_F\left(E_{p_1}\right) \left(1 - n_F\left(E_{p_2}\right)\right) \left(1 - n_F\left(E_{k_2}\right)\right)\,,
\end{split}
\end{equation}
where the three Fermi-Dirac distributions account for Pauli blocking and they need to be used if the particles involved are part of the population of the NS. The masses of the targets are effective masses if we are dealing with nucleons. Due to Pauli blocking, an interaction that takes place is the same as capturing the particle.

This computation needs a correction. The energies in the NS frame, $E_{p_2}$ and $E_{k_2}$, need to be computed to account for Pauli blocking. This quantity cannot be fully determined just in terms of $E_{p_1}$, $s$, and $t$. We need an extra angular parameter. We can do it in terms of the polar angle between the 3-vectors $\vec{p}_{k_1}$ and $\vec{p}_{p_1}$, $\phi_{k_1 p_1}$. We can introduce an integration over this variable, as follows
\begin{equation}
\begin{split}
\Omega^- (r) ={} &\frac{n_T (r)}{64 \pi^4 \, m_a \, n_\mathrm{free}} \times \frac{1}{\sqrt{\frac{\mathcal{E}^2}{g_{tt}} - 1}} \\ &\times\int dE_{p_1} \, ds \, dt \, d\phi_{k_1 p_1} \frac{\langle \mathcal{M}^2 \rangle}{g_s (m_a, m_T)} \frac{s \, E_{p_1}}{\beta_s (m_a, m_T)} \\ &\times n_F\left(E_{p_1}\right) \left(1 - n_F\left(E_{p_2}\right)\right) \left(1 - n_F\left(E_{k_2}\right)\right)\,.
\end{split}
\end{equation}

The limits of integration for $s$ is:
\begin{equation}
\begin{split}
 s_{\mathrm{min,1}} \le s \le s_{\mathrm{max}} \wedge (m_a + m_T)^2 \le s\,,
\end{split}
\end{equation}
such that $s_{\mathrm{min,1} / \mathrm{max}} \equiv m_a^2 + m_T^2 + 2 E_{k_1} E_{p_1} \mp 2 p_{k_1} p_{p_1}$. $s_{\mathrm{min}}$ is the maximum value of $s_{\mathrm{min,1}}$ and $(m_a + m_T)^2$. For $t$ we have:
\begin{equation}
\begin{split}
t_{\mathrm{min} / \mathrm{max}} ={} &m_1^2 + m_a^2 - \frac{(s + m_a^2 - m_T^2)(s + m_1^2 - m_2^2)}{2s} \\&\mp  \frac{\sqrt{(s + m_a^2 - m_T^2)^2 - 4 \, s \, m_a^2}}{2s} \\&\times \sqrt{(s + m_1^2 - m_2^2)^2 - 4 \, s \, m_1^2}\,.
\end{split}
\end{equation}

With this expression we can compute the probability of not interacting during a whole loop inside the star: $\eta_\mathrm{in} \equiv 2 \times \int_{r_\mathrm{min}}^{R_*} dr' \, (dt/dr') \, \Omega^-$, and the probability of interacting in one loop, without considering a possible decay of the ALP, would be $1 - \eta_\mathrm{in}$.

\subsection{Probability for ALPs not to decay}

We need to include the decay width $\Gamma$ of the ALP in the computation of the previous result. The probability of decaying between $\tau = \tau_1$ and $\tau =\tau_2$ is $\mathbb{P} = e^{- \Gamma \tau_1} - e^{- \Gamma \tau_2}$. Therefore, when we compute $\eta_\mathrm{in}$ for an $n$th loop, we need to consider that the particle has not decayed  in any of the previous loops. Let us consider that the motion started outside of the proto-NS. Then, we need to compute the probability of decaying in any of the first $n$ loops, outside of the star, $\mathbb{P}_n$. We will assume that the motion started just at the beginning of the section of the loop that lies outside the star.
\begin{equation}
\begin{split}
\mathbb{P}_n &= 1 - e^{- n \, \Gamma \tau_\mathrm{loop}}\,.
\end{split}
\end{equation}

Therefore, the probability of not decaying after $n$ loops is just $1 - \mathbb{P}_n = e^{- n \, \Gamma \tau_\mathrm{loop}}$. So, the probability of interacting with the star (or decaying inside), i.e., the probability of the ALP depositing all of its energy in the star in the $n$th loop is the same as the probability of not decaying in the first $n$ loops times the probability of not interacting in the first $n-1$ loops times the probabilities of interacting or decaying in the $n$th loop. So we have,
\begin{equation}
\begin{split}
\mathcal{P}_n &= e^{- n \, \Gamma \tau_\mathrm{loop}} \times \eta_\mathrm{in}^{n -1 } \times \left[ (1 - \eta_\mathrm{in}) \, + \, (e^{-\Gamma \tau_\mathrm{in}} - 1) \eta_\mathrm{in}   \right] \,,
\end{split}
\end{equation}
where if we just consider the first term in the square brackets we have the probability of neither decaying nor interacting after $n$ loops and interacting in the $n$th loop, while just the second term accounts for the probability of not interacting after $n$ loops and decaying in the ``inner" segment of the $n$th loop.

If we are measuring the history of these decays far from the star, from the production of the ALP flux to a time $t^\infty$, and if we consider that $t^\infty \gg t_\mathrm{loop}^\infty$, then we can assume that the probability is a uniform one during the loop, so that the probability of decaying between $[t^\infty, t^\infty + dt^\infty]$ is:
\begin{equation}
d\mathcal{P} (t^\infty) =  \mathcal{P}_{n = \left\lfloor \frac{t^\infty}{t_\mathrm{loop}^\infty} \right\rfloor} \times \frac{dt^\infty}{t_\mathrm{loop}^\infty} \,.
\end{equation}

At $m_a>2m_\mu=211$ MeV the ALP can decay to two muons at a rate that will deplete the cloud on timescales much too fast to be detected.
As such, we focus on masses $m_a\le200$ MeV to avoid this channel.

\subsection{Final expression}

The rate at which the ALPs deposit energy in the star can be computed by considering the energy of the ALP when it crosses the surface of the NS, $m_a \times \mathcal{E} \, / \, \sqrt{g_{tt}(R_*)} $. So, we would have
\begin{equation}
\frac{dE}{dt^\infty} = \int d\mathcal{E} \, d\mathbb{L} \frac{\partial^2N_a}{\partial\mathcal{E} \, \partial\mathbb{L}} \times \frac{d\mathcal{P}}{dt^\infty} (t^\infty, \mathcal{E}, \mathbb{L}) \times \frac{m_a \times \mathcal{E}}{\sqrt{g_{tt}(R_*)}}  \,.
\end{equation}
where we have added the dependence of $\mathcal{P}$ on $\mathcal{E}$ and $\mathbb{L}$ and the energy is measured as from the surface of the star.

If we consider that the only source of heating of the star is the ALP cloud, then we can compute the star temperature as in Ref.~\cite{Baryakhtar:2017dbj},
\begin{equation}
T^\infty = \left(\frac{dE/dt^\infty \times g_{tt}(R_*)^{3/2}}{4 \pi \sigma_\mathrm{SB} R_*^2} \right)^{1/4} \,.
\end{equation}
There is a subtlety in the expression for $T^\infty$. We first need to compute $dt$ at $r = R_*$ in order to measure the surface temperature: that would imply dividing the rate of deposited energy by $\sqrt{g_{tt}(R_*)}$. Then we need to multiply the temperature obtained with this rate by $\sqrt{g_{tt}(R_*)}$ in order to take it to infinity.

\section{Flux of ALPs from the SN}

The evolution of the differential local number density with respect to the ALP local energy and time can be found in Ref.~\cite{Alonso-Gonzalez:2024ems}:
\begin{equation}
\begin{split}
\frac{d^2 n_a}{dE_a \, dt} = \prod_k \int g_k \, \mathcal{D} \vec{p}_k \prod_{j\neq a} &\int \mathcal{D} \vec{p}^{\, \prime}_j \, (2\pi)^4 \delta^4 \left( P_i - P_f \right)\\
&\times \frac{\left| \vec{p}_a \right|}{4\pi^2} \left|\overline{\mathcal{M}} \right|^2 \mathcal{F} (E_k, E'_j)\,,
\end{split}
\end{equation}
where $\mathcal{D} \equiv \frac{d^3}{(2\pi)^3 2 E} $, $p_k = (E_k, \vec{p}_k)$ and $p'_j = (E_j, \vec{p}^{\, \prime}_j)$ are the initial and final 4-momenta respectively (excluding the ALP), $P_i$ and $P_f$ the total initial and final 4-momenta, $p_a = (E_a, \vec{p}_a)$ the 4-momentum of the ALP, $\left|\overline{\mathcal{M}} \right|^2$ is the squared spin-averaged matrix element of the process that produces the ALPs, $g_k$ is the degrees of freedom of the initial state, and $\mathcal{F} (E_k, E'_j) = f_k(E_k) \left(1 - f_j(E_j) \right)$ describe the energy distribution of the particles involved: a Fermi-Dirac distribution for fermions and a Bose-Einstein, for bosons.

If the couplings are high enough, we need to consider a trapping regime, where part of the flux gets absorbed by interaction of the ALPs with the SN material. This was first computed in  Ref.~\cite{Lella:2023bfb} and included in the evolution of the differential of the total number of ALPs per energy per time,
\begin{equation}
\begin{split}
\frac{d^2 N_a}{dE_a \, dt} = \int_0^\infty dr \, 4\pi r^2 \langle e^{-\tau\left(E_a^r, r\right)} \rangle \, \frac{d^2 n_a}{dE_a \, dt}(E_a, r)\,,
\end{split}
\end{equation}
where $\tau\left(E_a^r, r\right)$ is the optical depth, evaluated with the local energy of the ALP at $r$, $E_a^r$. The optical factor has the following form~\cite{Lella:2023bfb}
\begin{equation}
\begin{split}
\langle e^{-\tau\left(E_a^r, r\right)} \rangle = \frac{1}{2} \int_{-1}^1 d\mu \, e^{-\int_0^\infty ds \, \Gamma_a(E_a^r, \sqrt{r^2 + s^2 + 2 r s \mu})}\,,
\end{split}
\end{equation}
where $\mu \equiv \cos \theta$, and $\theta$ is the angle between the ALP propagation direction and the radial vector from the origin to the position where the ALP was produced, $\vec{r}$. $\Gamma_a (E, r) \equiv \lambda_a^{-1} (E, r) \left( 1 - e^{-E / T(r)} \right)$ is the absorption rate, computed by considering the temperature profile, $T(r)$ and the ALP mean free path in the proto-NS core, $\lambda_a (E, r)$.

To compute the energy of the ALP at the radial position $\sqrt{r^2 + s^2 + 2 r s \mu}$, when it was originally produced at $r$ with an energy of $E_a$, we have:
\begin{equation}
\begin{split}
E_a^r = E_a \frac{\sqrt{1 - 2\Delta\Phi(r)}}{\sqrt{1 - 2\Delta\Phi(\sqrt{r^2 + s^2 + 2 r s \mu})}}\,,
\end{split}
\end{equation}
where the potential is,
\begin{equation}
\begin{split}
\Delta\Phi(r) = G \int_r^\infty dr' \frac{m_\mathrm{enc} (r')}{r^{\prime 2}}\,,
\end{split}
\end{equation}
with  $m_\mathrm{enc} (r)$ the mass enclosed up to a radius of $r$.

From these expressions we can obtain the differential number of ALPs with respect to the parameter $\mathcal{E} \equiv E^\infty_a / m_a$. We are just considering ALPs that cannot escape 
\begin{equation}
\begin{split}
\frac{dN_a}{d \mathcal{E}} = m_a &\int_{t_\mathrm{min}}^{t_\mathrm{max}} dt \int_0^\infty dr \, 4\pi r^2 \frac{\langle e^{-\tau\left(E_a^r, r\right)} \rangle}{\sqrt{1 - 2\Delta\Phi(r)}} \\&\times \frac{d^2 n_a}{dE_a \, dt} \left(r, t, \mathcal{E} \, m_a / \sqrt{1 - 2\Delta\Phi(r)} \right) \,.
\end{split}
\end{equation}

In order to include the angular momentum per mass dependence, we can add an integral $\frac{1}{2}\int_{-1}^1 d\cos \theta $, where $\theta$ is the angle between a radius that goes through the origin and the direction of the flux. We will assume an isotropic flux produced at each position $\vec{r}$. Then, it can be shown that,
{\small
\begin{equation}
\begin{split}
\mathbb{L} &= \frac{r \, \mathcal{E}}{\left(1 - 2\Delta\Phi(r)\right)} \sqrt{\mathcal{E}^2 - 1+ 2\Delta\Phi(r)} \sin \theta\,,\\
\cos \theta &= \pm \frac{\sqrt{r^2 \mathcal{E}^2 \left( -1 + \mathcal{E}^2 + 2\Delta\Phi(r) \right) - \mathbb{L}^2 \left( 1 - 2\Delta\Phi(r) \right)^2}}{r \, \, \mathcal{E} \sqrt{\mathcal{E}^2 - 1 + 2\Delta\Phi(r)}}\,,\\
\frac{d\mathbb{L}}{d\cos \theta} &= \frac{r \, \, \mathcal{E} \sqrt{\mathcal{E}^2 - 1 + 2\Delta\Phi(r)}}{\mathbb{L} (1 - 2\Delta\Phi(r))^2} \\& \ \ \ \times \sqrt{r^2 \mathcal{E}^2 \left( -1 + \mathcal{E}^2 + 2\Delta\Phi(r) \right) - \mathbb{L}^2 \left( 1 - 2\Delta\Phi(r) \right)^2}\,.
\end{split}
\end{equation}}

The conversion between the variables is not single valued. We will integrate in $\mathbb{L}$ and consider two paths: ingoing (in) and outgoing (out), with respect to the origin. This apparent double counting is related to the double value of the transformation from $\cos \theta$ to $\mathbb{L}$.
{\small
\begin{equation}
\begin{split}
\frac{d^2 N_a}{d \mathcal{E} \, d \mathbb{L}} = &\frac{m_a}{2} \int_{t_\mathrm{min}}^{t_\mathrm{max}} dt \int_0^\infty dr \, 4\pi r \\&\times \frac{\mathbb{L} \left(1 - 2\Delta\Phi(r)\right)}{ \sqrt{r^2 \mathcal{E}^2 \left( -1 + \mathcal{E}^2 + 2\Delta\Phi(r) \right) - \mathbb{L}^2 \left( 1 - 2\Delta\Phi(r) \right)^2}}  \\&\times \frac{\langle e^{-\tau^\mathrm{in}\left(E_a^r, \mathbb{L} , r\right)} \rangle + \langle e^{-\tau^\mathrm{out}\left(E_a^r, \mathbb{L} , r\right)} \rangle}{\mathcal{E} \, \sqrt{\mathcal{E}^2 - 1 + 2\Delta\Phi(r)}} \\&\times \frac{d^2 n_a}{dE_a \, dt} \left(r, t, \mathcal{E} \, m_a / \sqrt{1 - 2\Delta\Phi(r)} \right)
\\&\times \Theta\left( 1 - \mathcal{E}\right)\,.
\end{split}
\end{equation}}

We can compute $\langle e^{-\tau^\mathrm{in / out}\left(E_a^r, \mathbb{L} , r\right)} \rangle$ in the same fashion as with the NS, but by taking into account the SN. In order to do this, we need to compute the interaction rate for the ALP in the SN, which we will call $\Omega^-_\mathrm{SN}$. By following the same steps as before, we get to the following expression:
\begin{equation}
\begin{split}
\Omega^-_\mathrm{SN} (\mathcal{E}, r) ={} & \frac{3  \, n_\mu}{64 \pi \, E_a \, k_a \, (\mu_\mu(2 m_\mu + \mu_\mu))^{3/2}} \\
&\times \int d E_\mu \, ds \, dt | \overline{\mathcal{M}}|^2 \\
&\times \frac{\sqrt{s E_a E_\mu - \left( E_a - E_\mu \right) \left( m_\mu^2 \, E_a + m_a^2 \, E_\mu \right)}}{(s - m_\mu^2)^2} \\
&\times n_F (E_\mu) \left( 1 - n_F(E_\mu^\mathrm{out}) \right)\,,
\end{split}
\end{equation}
where $E_a = \mathcal{E} \, m_a / \sqrt{1 - 2\Delta\Phi(r)}$, $k_a \equiv \sqrt{E_a^2 - m_a^2}$, $m_\mu$, $E_\mu$, $\mu_\mu$ and $n_\mu$ are the muon target mass, energy, chemical potential and number density respectively, $| \overline{\mathcal{M}}|^2$ is the averaged square matrix element of the process by which the ALP is absorbed, $s$ and $t$ are the Mandelstam variables, and $n_F$ is the Fermi-Dirac distribution for the muons. $E_\mu^\mathrm{out}$ is the energy of the outgoing muon. All quantities that depend on the position of the interaction should be evaluated at $r$, that is how this dependence is present. Then, we can find the absorption factors as:
{\small
\begin{equation}
\begin{split}
\langle e^{-\tau^\mathrm{out}\left(E_a^r, \mathbb{L} , r\right)} \rangle &= \exp\left( - \int_{r}^{r_\mathrm{max}} dr ' \, \sqrt{g_{rr}} \frac{\Omega^-_\mathrm{SN} (\mathcal{E}, r')}{\sqrt{\frac{\mathcal{E}^2}{g_{tt}} - 1 - \frac{\mathbb{L}^2}{r^{\prime 2}}}} \right)\,,\\
\langle e^{-\tau^\mathrm{in}\left(E_a^r, \mathbb{L} , r\right)} \rangle &= \langle e^{-\tau^\mathrm{out}\left(E_a^r, \mathbb{L} , r\right)} \rangle \\& \ \ \ \times \exp\left( - 2\int_{r_\mathrm{min}}^r dr ' \, \sqrt{g_{rr}} \frac{\Omega^-_\mathrm{SN} (\mathcal{E}, r')}{\sqrt{\frac{\mathcal{E}^2}{g_{tt}} - 1 - \frac{\mathbb{L}^2}{r^{\prime 2}}}} \right)\,,
\end{split}
\end{equation}}

\subsection{Optically thin limit at production}
If we neglect any reabsorption of ALPs during their production during the SN, then the final flux takes the following form,
{\footnotesize
\begin{equation}
\begin{split}
\frac{d^2 N_a}{d \mathcal{E} \, d \mathbb{L}} = 4 \, \pi \, m_a &\int_{t_\mathrm{min}}^{t_\mathrm{max}} dt \int_0^\infty dr \, \frac{r}{\mathcal{E} \sqrt{\mathcal{E}^2 - 1 + 2\Delta\Phi(r)}} \\&\times \frac{\mathbb{L} \left(1 - 2\Delta\Phi(r)\right)}{ \sqrt{r^2 \mathcal{E}^2 \left( -1 + \mathcal{E}^2 + 2\Delta\Phi(r) \right) - \mathbb{L}^2 \left( 1 - 2\Delta\Phi(r) \right)^2}} \\&\times \frac{d^2 n_a}{dE_a \, dt} \left(r, t, \mathcal{E} \, m_a / \sqrt{1 - 2\Delta\Phi(r)} \right)
\\&\times \Theta\left( 1 - \mathcal{E}\right)\,.
\end{split}
\end{equation}}

If on top of this, we consider the production to be mainly due to a SN profile at some time, for a period $\Delta t_\mathrm{SN}$, which we nominally take to be 1.5 s, then the final flux is
\begin{equation}
\begin{split}
\frac{d^2 N_a}{d \mathcal{E} \, d \mathbb{L}} ={} &4 \, \pi \, m_a \, \Delta t_\mathrm{SN} \int_0^\infty dr \, \frac{r}{\mathcal{E} \sqrt{\mathcal{E}^2 - 1 + 2\Delta\Phi(r)}} \\&\times \frac{\mathbb{L} \left(1 - 2\Delta\Phi(r) \right)}{ \sqrt{r^2 \mathcal{E}^2 \left( -1 + \mathcal{E}^2 + 2\Delta\Phi(r) \right) - \mathbb{L}^2 \left( 1 - 2\Delta\Phi(r) \right)^2}} \\&\times \frac{d^2 n_a}{dE_a \, dt} \left(r, E \to \mathcal{E} \, m_a / \sqrt{1 - 2\Delta\Phi(r)} \right)
\\&\times \Theta\left( 1 - \mathcal{E}\right)\,.
\end{split}
\end{equation}

\begin{figure}
    \centering
    \includegraphics[width=0.99\linewidth]{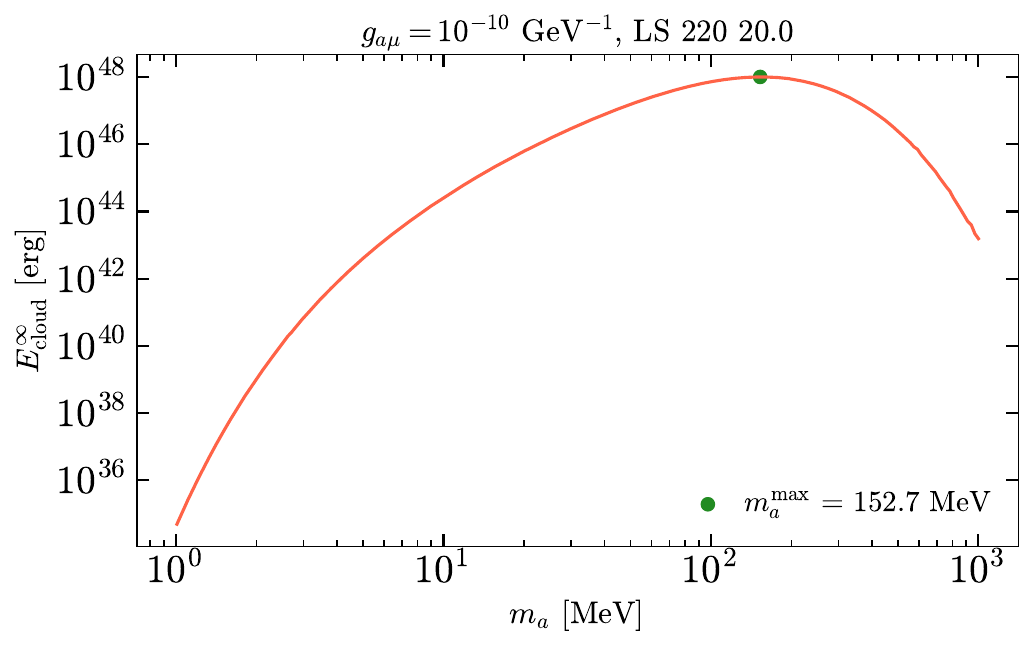}
    \caption{Total energy in the cloud of gravitationally bound ALPs immediately after the explosion for different ALP masses with coupling $g_{a\mu}=10^{-10}$ GeV$^{-1}$ using the LS 220 20.0 supernova model and a $1.4 \, M_\odot$ neutron star. We also highlight the ALP mass that maximizes the energetics, which is $m_a\sim 150$ MeV.}
    \label{fig:cloud energy}
\end{figure}

We then integrate this distribution times the energy to find the total energy in the cloud immediately after the CCSN, as a function of ALP mass.
We show our results in Fig.~\ref{fig:cloud energy}.
This shows that the maximum energy is realized for ALP masses $\sim150$ MeV.
At larger masses, the production of ALPs is increasingly suppressed thermally by the temperature of the CCSN.
At lower masses the ALPs are readily produced, but nearly all of them free stream away and are not gravitationally bound.
We do not consider feedback effects (e.g.~the loss of energetics within the CCSN which will reduce the production rate over time if the rate is large enough) \cite{Suliga:2020vpz} and instead ensure that we remain safely below the total energetics of the CCSN.

\begin{figure}
    \centering
    \includegraphics[width=0.99\linewidth]{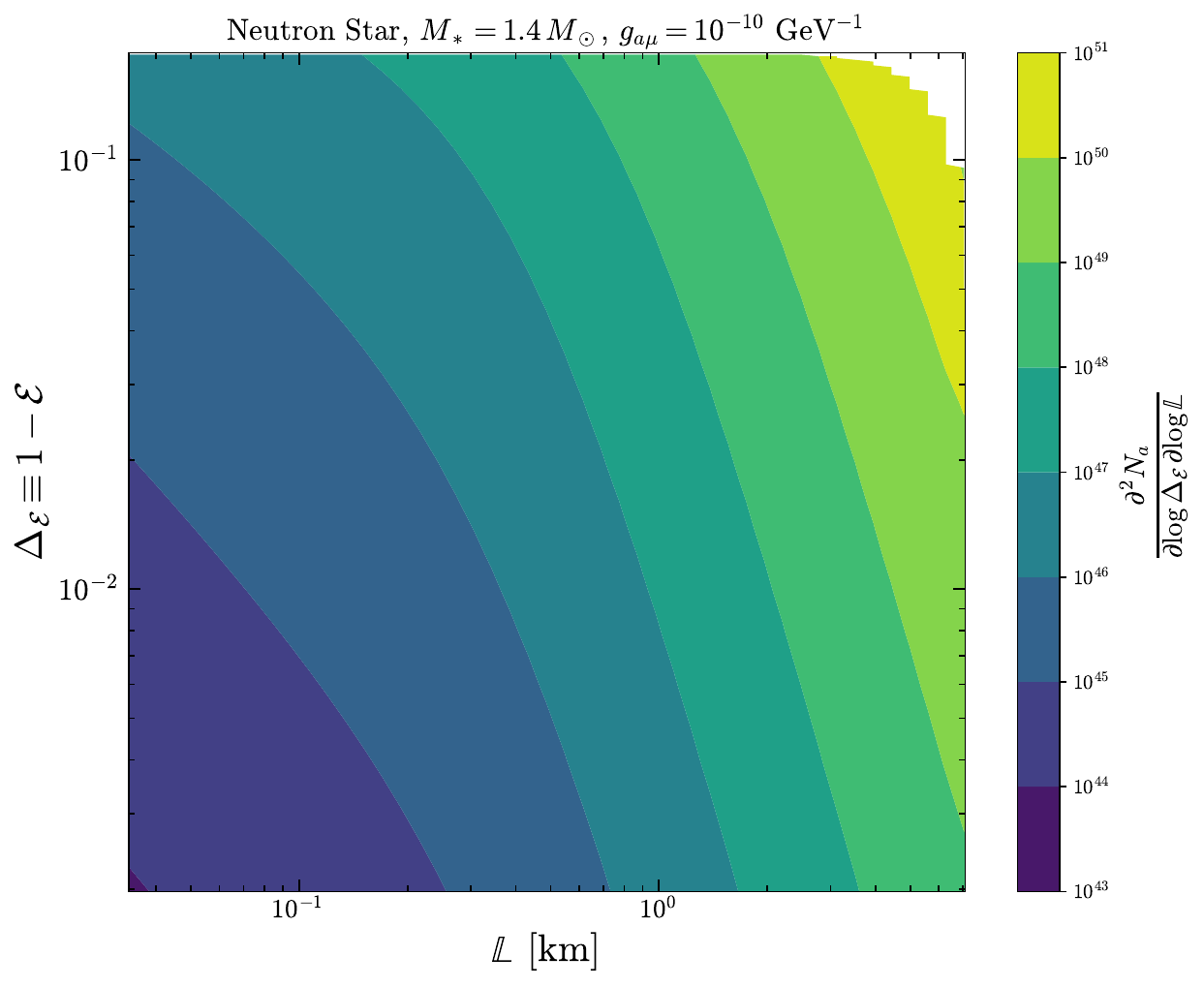}
    \caption{Differential distribution of bound ALPs as a function of $\log \Delta_\mathcal{E}$ and $\log \mathbb{L}$, such that $\Delta_\mathcal{E} \equiv 1 - \mathcal{E}$. For the example shown, the coupling is $g_{a\mu}=10^{-10}$ GeV$^{-1}$, the supernova model used is LS 220 20.0, and the neutron star mass is $1.4 \, M_\odot$.}
    \label{fig:fluxes}
\end{figure}

\begin{figure*}
    \centering
    \includegraphics[width=0.49\linewidth]{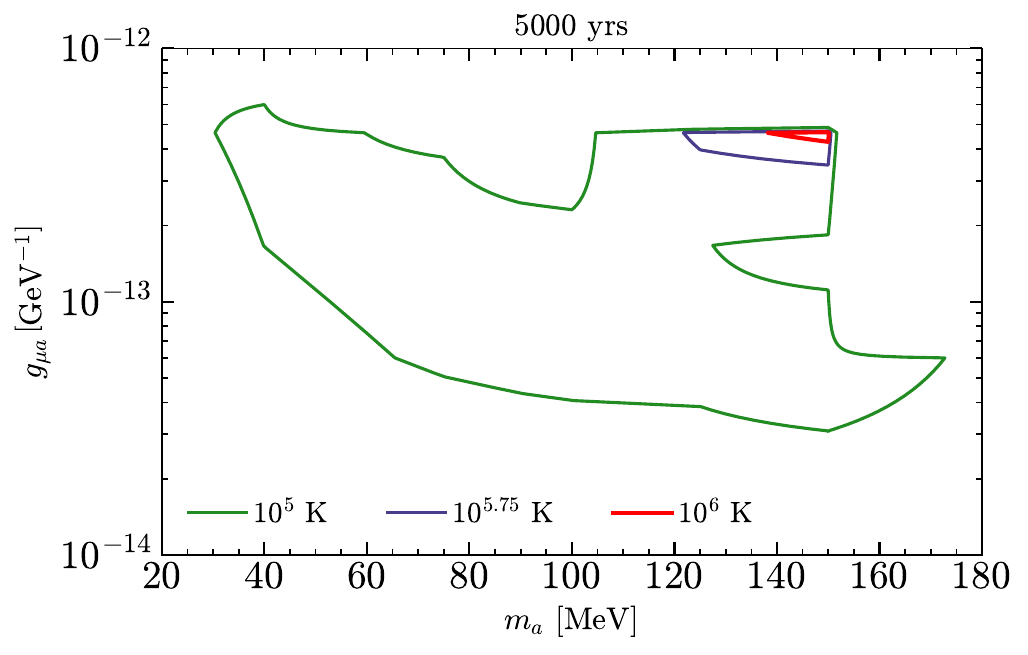}
    \includegraphics[width=0.49\linewidth]{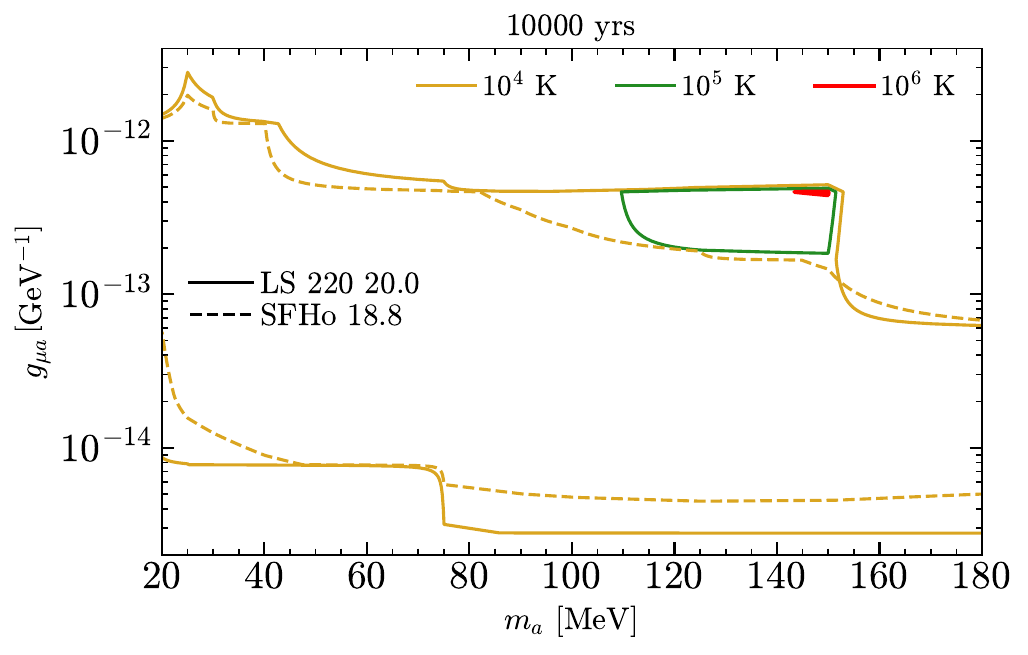}
    \caption{ Regions in the ALP parameter space where the neutron star can be heated to $10^{5}$, $10^{5.75}$ and $10^{6}$ K after $5 \times 10^3$  years (\textit{left}), with a maximum temperature of $10^{6.10}$ K, and temperatures of $10^{4}$, $10^{5}$ and $10^{6}$ K after $10^4$  years (\textit{right}), with a maximum temperature of $10^{6.06}$ K.
    Existing constraints are at much larger couplings $g_{a\mu}\sim10^{-8}$ GeV$^{-1}$ \cite{Bollig:2020xdr,Croon:2020lrf}.}
    \label{fig:contours_T}
\end{figure*}

Our results are shown in Fig.~\ref{fig:contours_T} which show the expected heating of a NS after 5000 or 10,000 years as a function of ALP mass and coupling.
The highest temperature achieved at 5000 years is $10^{6.1}$ K ($1.3\times 10^6$ K) for ALP masses about 140 MeV and couplings at a few times $10^{-13}$ GeV$^{-1}$ for the LS 220 20.0 SN model.
At 10,000 years the highest temperature is $10^{6.06}$ K ($1.15\e6$ K) for similar parameters.
The ALP parameters leading to the highest temperatures are just disfavored from NS observations; see section \ref{sec:neutron stars}.
Constraints from the SFHo 18.8 CCSN model yield lower temperatures.
For comparison, existing constraints from SN cooling and the CMB are at the level of $g_{a\mu}\lesssim 10^{-9}$ GeV$^{-1}$ \cite{Bollig:2020xdr,Croon:2020lrf}, a factor of about $10^4$  weaker than the region of interest relevant here.
We note that we \emph{only} include contributions to the temperature from the ALP ash cloud and conservatively ignore any SM contributions.

\section{Photon flux to Earth}

The flux of photons originating from $a \to \gamma \gamma$ can be understood in the spherical symmetric limit of the fluxes as the isotropic radiation of photons from the ALPs orbiting the neutron star. There are three elements to take into account to compute the fluxes: (1) the number of ALPs that orbit the star ($\partial^2 N_a / \partial\mathcal{E}\partial\mathbb{L}$), regardless of whether they enter its volume or not; (2) the probability rate of decaying at each time interval $[t, t + dt]$ without having interacted with the NS material, which should be mapped to each particle in its proper time interval $[\tau, \tau + d\tau]$ through the variables $\mathcal{E}$ and $\mathbb{L}$; and (3) the number of photons $dN_\gamma$ we get from each process of decay in the energy interval $[E_\gamma, E_\gamma + dE_\gamma]$. The first element has already been computed, so we need the second and the third one.

\subsection{Probability of decaying outside}

If we study the behavior of particles within $[\mathcal{E}, \mathcal{E} + d\mathcal{E}]$ and $[\mathbb{L}, \mathbb{L} + d\mathbb{L}]$ in the phase space of our orbiting ALPs, then we can compute the probability of generating a couple of photons between $[t, t + dt]$ by mapping it to $[\tau, \tau + d\tau]$ through $\tau \to \tau(t, \mathcal{E}, \mathbb{L})$. The probability is:
\begin{equation}
\begin{split}
d\mathcal{P} =  \Gamma \, \eta_\mathrm{in}^{\left\lfloor \frac{\tau}{\tau_\mathrm{loop}} \right\rfloor} \, e^{\Gamma \, \tau} \, \Theta\left( r - r_\mathrm{NS}\right) \, d\tau\,,
\end{split}
\end{equation}
where $\Gamma$ is the decay width and $\eta_\mathrm{in}$ is the optical factor already defined and which should be set to $1$ in case the ALP does not enter the star. The quantity $\left\lfloor \tau / \tau_\mathrm{loop} \right\rfloor$ represents the number of complete loops already performed. The Heaviside function $\Theta\left( r - r_\mathrm{NS}\right)$ is just accounting for a decay outside the star.

We can easily map the proper time with the time as seen far from the star, which is precisely the coordinate time:
\begin{equation}
\begin{split}
t =  \int_0^\tau \frac{\mathcal{E}}{1 - \frac{r_s}{r(\tau', \mathcal{E}, \mathbb{L})}} d\tau'\,,
\end{split}
\end{equation}
where the radial position $r$ is expressed in terms of the proper time, $\mathcal{E}$ and $\mathbb{L}$, by inverting numerically Eq.~(\ref{eq:tau_in_r}). We can do this for one loop and then use periodicity. The differential can also be expressed in terms of the coordinate $t$:
\begin{equation}
\begin{split}
d\tau = \left(1 - \frac{r_s}{r(\tau', \mathcal{E}, \mathbb{L})}\right) \frac{dt}{\mathcal{E}}\,.
\end{split}
\end{equation}

\subsection{Decay kinematics}

In the center of mass (CM) frame, the energy of each photon equals $E_\gamma^\mathrm{CM} = m_a / 2$. When we boost it along the motion of the ALP, considering the CM emission  angle is zero in this direction, and we consider the gravitational redshift, we get the energy of each photon as seen far from the star:
\begin{equation}
\label{eq:photon_energies}
\begin{split}
E_\gamma^{1,2 (\infty)} = \frac{m_a}{2} \left( \mathcal{E} \pm \sqrt{\mathcal{E}^2 - 1 + r_s/r} \cos \theta_\mathrm{cm} \right)\,.
\end{split}
\end{equation}

Since $\cos \theta_\mathrm{cm}$ is uniformly distributed, the distribution of each photon for these decays is:
\begin{equation}
\begin{split}
f_\gamma (E_\gamma) \, dE_\gamma = \frac{dE_\gamma}{m_a \sqrt{\mathcal{E}^2 - 1 + r_s/r}} \times \Theta_\gamma\,,
\end{split}
\end{equation}
where $\Theta_\gamma \equiv \Theta \left( E_\gamma^\mathrm{max} - E_\gamma \right) \times \Theta \left( E_\gamma - E_\gamma^\mathrm{min} \right)$, and $E_\gamma^\mathrm{max}$ ($E_\gamma^\mathrm{min}$) can be obtained by making the cosine equal to $1$ and picking the positive (negative) sign in Eq.~\ref{eq:photon_energies}.
Since for each non vanishing energy we have two possible solutions, one for each photon, which correspond to $\cos \theta_\mathrm{cm}$ and $-\cos \theta_\mathrm{cm}$, then we need to add a factor of $2$ to get the relation between the number of photons we get within $[E_\gamma, E_\gamma + dE_\gamma]$:
\begin{equation}
\begin{split}
\frac{dN_\gamma}{dE_\gamma} = \frac{2}{m_a \sqrt{\mathcal{E}^2 - 1 + r_s/r}} \times \Theta_\gamma\,.
\end{split}
\end{equation}

\subsection{Photon flux}

Putting everything together, and considering the NS is at a distance of $d_\mathrm{NS}$ from Earth, we have:
\begin{widetext}
\begin{equation}
\begin{split}
\frac{d\Phi_\gamma}{dE_\gamma} = \frac{\Gamma}{2 \pi d_\mathrm{NS}^2 m_a} \int \frac{d\mathcal{E}}{\mathcal{E}} \int d\mathbb{L} \frac{\partial^2 N_a}{\partial \mathcal{E} \partial \mathbb{L}} \frac{1 - r_s / r(t, \mathcal{E}, \mathbb{L})}{\sqrt{\mathcal{E}^2 - 1 + r_s/r(t, \mathcal{E}, \mathbb{L})}} \eta_\mathrm{in}^{\left\lfloor \frac{\tau(t, \mathcal{E}, \mathbb{L})}{\tau_\mathrm{loop}(\mathcal{E}, \mathbb{L})} \right\rfloor} \, e^{\Gamma \, \tau(t, \mathcal{E}, \mathbb{L})} \, \Theta\left( r(t, \mathcal{E}, \mathbb{L}) - r_\mathrm{NS}\right) \times \Theta_\gamma\,.
\end{split}
\end{equation}
\end{widetext}

It is important to mention that if the star is moving with respect to us, then there is an extra correction that would need to be accounted for. If the star is moving at a speed of $v_\mathrm{NS}$ and this direction makes an angle equal to $\theta_\mathrm{NS}$ with respect to the line-of-sight (LOS) in the frame of the star, then the energy $E_\gamma^\mathrm{NS}$ of the photon would be modified due to a Doppler effect. This would also affect the differential flux. The modified values are,
\begin{equation}
\begin{split}
E_\gamma^\mathrm{obs} &=  \Delta_\mathrm{NS} \times E_\gamma^\mathrm{NS}\,,\\
\frac{d\Phi_\gamma^\mathrm{obs}}{d E_\gamma^\mathrm{obs}} &= \Delta_\mathrm{NS}^2 \times \frac{d\Phi_\gamma^\mathrm{NS}}{d E_\gamma^\mathrm{NS}}\,,\\
\Delta_\mathrm{NS} &= \frac{1 + v_\mathrm{NS} \cos \theta_\mathrm{NS}}{\sqrt{1 - v_\mathrm{NS}^2}}\,,
\end{split}
\end{equation}
where we are also considering the relativistic aberration that affects the solid angle, $d\Omega_\gamma \to \Delta_\mathrm{NS}^{-2} \times d\Omega_\gamma$, of the flux and the relativistic effect on the time interval, $dt \to \Delta_\mathrm{NS}^{-1} \times dt$, both part of the definition of a flux.

\begin{figure*}
    \centering
    \includegraphics[width=0.49\linewidth]{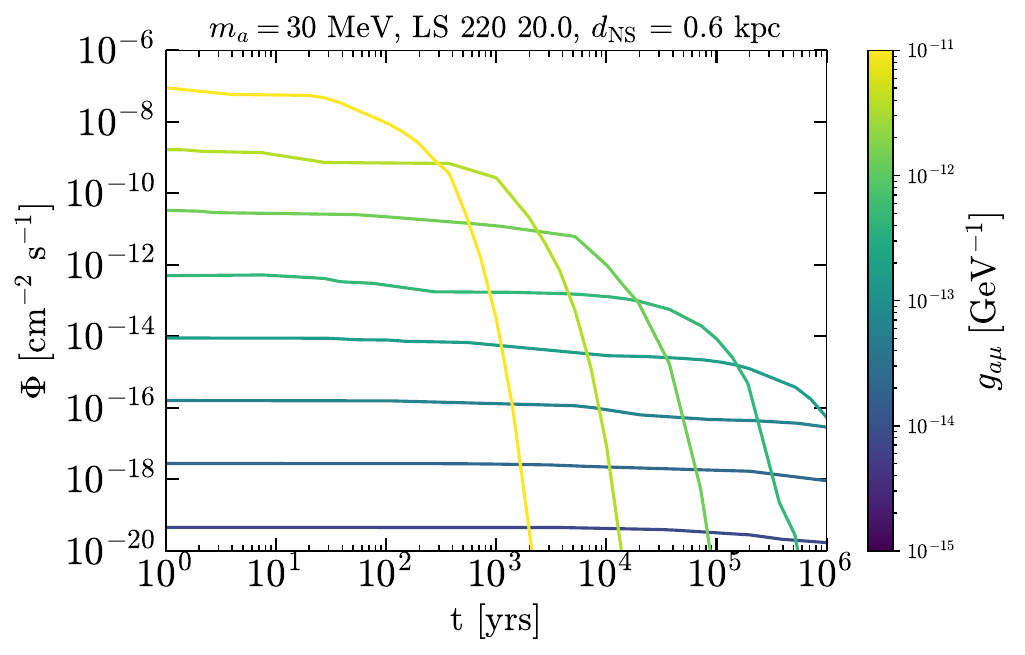}
    \includegraphics[width=0.49\linewidth]{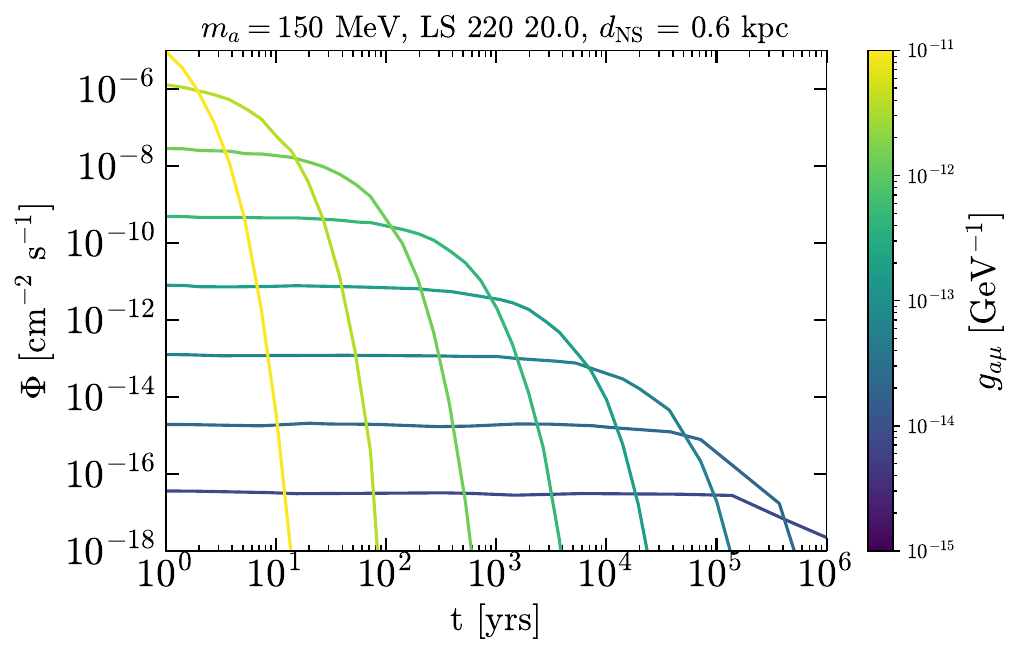}
    \includegraphics[width=0.49\linewidth]{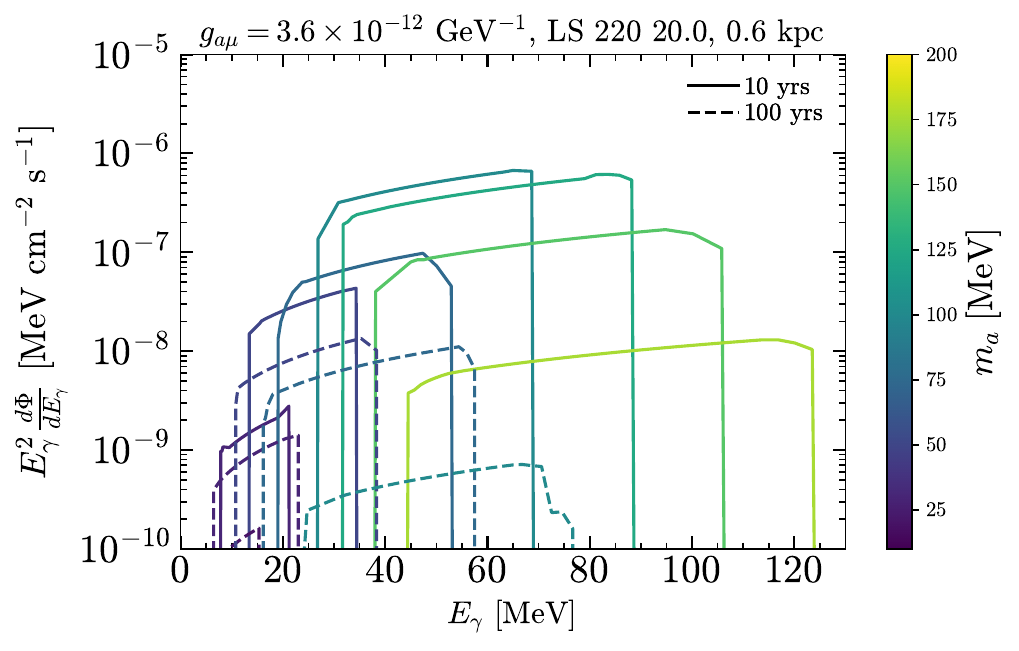}
    \caption{ \textit{Upper plots}: Total flux of photons at different times and for different couplings from a NS like B1727-47 (J1731-4744), at 0.6 kpc. We have selected two cases: a $30$ MeV pseudoscalar (\textit{left}), and a $150$ MeV one (\textit{right}). \textit{Lower plot}: Differential fluxes from  a NS like B1727-47 (J1731-4744) after $10$ (solid lines) and $100$ yrs (dashed lines).}
    \label{fig:Phi_gamma}
\end{figure*}

Given a fixed energy of the ALP, the boost acts uniformly on different angles with respect to the emission of the photon. Since the variation of energy along the geodesic is sufficiently small, the differential flux of photons is very flat. This is a particular signature that distinguishes the photons produced by this mechanism from other sources of gamma-rays, which tend to fall with energy. This feature can be seen on the bottom plot in Fig.~\ref{fig:Phi_gamma}, where the slight increase in the curves is due to the factor $E_\gamma^2$, since the differential flux is flat.

\section{Neutron Stars}
\label{sec:neutron stars}
Testing the ALP cloud requires measuring anomalous properties of NSs.
The two possible signatures discussed are heating of NSs due to the delayed re-scattering of ALPs with the NS, or a gamma ray flux in the MeV range coming from NSs.
Both signatures will be most effective for NSs that are known to be young, while the latter also requires that it is close.

Estimating the age of NSs is, in general, a challenging task, and now in the presence of new physics modifying cooling, it is even harder yet.
While spindown time provides some information on the age of a NS, it is not extremely reliable except on time scales much longer than we are interested in for this study \cite{King:2024vjk}.
In general, the most robust way to get an accurate age measurement of a NS is through a connection with an historical human observation.  

In Ref.~\cite{Potekhin:2020ttj} a number of NSs with age and temperature measurements, estimates, and limits are provided.
There are three notable NSs to consider.

First, J0205+6449 (3C 58) at a distance of 2 kpc \cite{Kothes:2013hka}.
Some decades ago there was a suggestion that this was the remnant of the SN observed in 1181 AD by Chinese and Japanese astronomers \cite{1971QJRAS..12...10S,Kothes:2013hka}, since then this link has been called into question \cite{Bucciantini:2025fdm}, but it may be only several thousand years old \cite{Bietenholz:2006vf}.
Its spindown age is 5 kyr and actual ages are often, although not always,  younger than that; we take 5 kyr as its age as a useful benchmark.
The main reason this NS is notable is due to its relatively low temperature, especially for a NS believed to be quite young, $T^\infty=49$ eV$=10^{5.75}$ K with good precision \cite{Potekhin:2020ttj}.

Second, B1727-47 (J1731-4744) at a distance of 0.6 kpc with an age estimate of about 50 kyr \cite{Shternin:2019fyf}.
The temperature \emph{upper limit} is $T^\infty<33$ eV, or $T^\infty<10^{5.58}$ K \cite{Potekhin:2020ttj}.
This makes B1727-47 a prime target for future observations by telescopes such as JWST, the recently launched Nancy Roman Space Telescope, and the planned Thirty Meter Telescope down to $10^3-10^4$ K \cite{Baryakhtar:2017dbj,Bramante:2021dyx,Sarkar:2026fge}.

Third, B2334+61 at a distance of 0.7 kpc with an age estimate of 7.7 kyr, although with sizable uncertainties.
The temperature is measured to be $T^\infty=38$ eV$=10^{5.64}$ K \cite{Potekhin:2020ttj}.

For reheating purposes, the first one is the best; the young age is essential and the distance is less important, provided that the temperature can be measured. For gamma rays, either the second or third could do well due to their close distance and relatively young ages, but B2334+61 is close to the galactic plane making a good measurement challenging. For B1727-47, the spectrum has been measured by the Fermi gamma ray space telescope \cite{Fermi-LAT:2023zzt}; in the 50-100 MeV bin, the upper limit is $4.4\e{-6}$ MeV/cm$^2$/s. In the next bin, 100-300 MeV, the upper limit is $1.6\e{-6}$ MeV/cm$^2$/s. Based on the results shown in Fig.~\ref{fig:Phi_gamma}, we conclude that a signal from the ALP cloud decay into gamma rays would likely not lead to an observable signal for our underlying model.

We briefly mention two other NSs of interest.
First, SN1987A at a distance of 51.4 kpc and an age of 39 years, for which the NS has recently been identified \cite{Cigan:2019shp,Greco:2021sfi}.
The temperature upper limit is $T^\infty<200$ eV, $T^\infty<10^{6.4}$ K \cite{Fransson:2024csf} but may well improve in the future.
Second, Cas A is estimated to be about 320-340 years old without a clear human detection, and currently has a somewhat uncertain temperature measurement of $T^\infty\in[123,185]$ eV which is $\in[10^{6.15}-10^{6.33}]$ K \cite{Potekhin:2020ttj}, right at and beyond our maximum heating levels; if future measurements favor a lower temperature then additional parameter space may be disfavored.

NSs are often born with some angular momentum, although typically considerably less than in older NSs which have more time to be spun up \cite{Du:2024gfi}; the presence of new physics may alter this.
At these levels, the dimensionless spin parameter $a^*\equiv J/GM^2$ is at the few percent level.
This results in a slight shift in the gravitationally bound orbits depending on if they are prograde or retrograde.
Due to the fact that the bound ALPs are expected to come from the low momentum tail of the distribution at production, we expect that this effect will very slightly increase the energetics in the cloud, thus ignoring it is either a valid approximation or slightly conservative.

\section{Discussion}

We have computed ALP cloud fluxes gravitationally bound to a NS, produced during the explosion of a supernova. From these fluxes we have been able to estimate the heating of a $1.4 \, M_\odot$ NS and the emission of photons through the decay of the cloud. We have tested different masses of ALP below $2 \, m_\mu$, so that the decays are just into photons. 
We have considered two models of supernova explosions: SFHo 18.8 and LS 220 20.0. The data were taken from Ref.~\cite{Bollig:2020xdr}\footnote{For the full profile, we refer the reader to the Garching Core-Collapse Supernova Archive, \url{https://wwwmpa.mpa-garching.mpg.de/ccsnarchive/archive.html.}}. The NS was modeled using the BSk-25 (Brussels-Montreal) equation of state~\cite{Goriely:2010bm, Pearson:2011zz, Pearson:2012hz, Goriely:2013xba, Potekhin:2013qqa, Pearson:2018tkr} and the profile of the star was produced by a modified version of the software \textit{CompactObject}~\cite{Huang:2023grj, Huang:2024ewv, Huang:2024rfg, Huang:2024rvj}. One important remark is that the simulations performed rely on a sufficiently fast evolution of the proto-NS to a stable state described independently of its temperature with respect to the first stages of evolutions from the SN. The computations treated general relativistic effects thoroughly. This makes the results much more reliable with respect to estimations that just consider Newtonian approximations.

In Fig.~\ref{fig:fluxes}, we can see the distribution of ALPs in the ash cloud for a fixed coupling of $g_{a\mu} = 10^{-10}$ GeV$^{-1}$, as a reference value, expressed as $\partial^2 N_a / \partial \log \Delta_\mathcal{E} \partial \log \mathbb{L}$, where $\Delta_\mathcal{E} \equiv 1 - \mathcal{E}$ and $\mathbb{L}$ is in km. The distribution is larger for higher angular momentum $\mathbb{L}$ and lower $\mathcal{E}$ (higher $\Delta_\mathcal{E}$). For the lowest values of $\mathcal{E}$, some values of $\mathbb{L}$ are kinematically forbidden, as can be seen on the top right corner of the plot. It can also be seen that the distribution is more dependent on $\mathbb{L}$, rather than on $\mathcal{E}$. Here, we are producing fluxes of ALPs that can pass through the star at some point. Higher angular momenta produce orbits with a lower radial minimum position, $r_\mathrm{min}$, as can also be seen in Fig.~\ref{fig:geodesics}. Therefore, particles with a higher $\mathbb{L}$ have a higher probability of hitting the star at some point.

These ALPs have an impact on the NS heating.
However, we may have a very high flux of ALPs that heat the star very slowly, because they spend most of the time out of the star. We can see in Fig.~\ref{fig:tinf_loop} how higher values of $\mathcal{E}$ generate much longer orbits, where the ALPs will spend most of their time out of the volume of the NS, not being capable of efficiently scattering with it in short times.
More generally, couplings affect the reheating of the NS in two opposite ways. Let us assume that we want to heat a star at some fixed time of its evolution.
We also safely assume that the coupling is not high enough to generate opacity at the ALP production during the SN explosion: if the SN were opaque, then the NS would certainly be heated on timescales much too short to be observable. The higher the coupling, the stronger the flux and, consequently, the more the energy that can be deposited for heating the NS. However, at the same time, when couplings are stronger, then the star is heated faster, so the ash cloud will deplete before the time we make the measurement. Furthermore, higher couplings lead to faster decays also depleting the ash cloud faster. Therefore, there is a window where heating a NS of a particular age is suitable. We can see that for times of $5\times10^3 - 10^4$ yrs, we find that relevant couplings are roughly $10^{-15} - 10^{-11}$ GeV$^{-1}$, for ALP masses within $10 \, \mathrm{MeV} \le m_a < 2\,m_\mu$. This is much lower than the current constraints, around $10^{-8}$ GeV$^{-1}$ \cite{Bollig:2020xdr,Croon:2020lrf}. After $5\times10^3$ yrs, we can heat the star up to $10^{6.10}$ K, while up to $10^{6.06}$ K for $10^4$ yrs, these temperatures are only from the new physics and are in addition to any other standard heat source in the NS.  This is just enough for a small region of parameter space to be disfavored by observations of J0205+6449.
In addition, if future observations detect more NSs with low temperature measurements and young age estimates, one may be able to use our calculations to further constrain the muon-philic model adopted in our work.

We conservatively ignore the SM contribution to the NS temperature, which would add to the total temperature and improve the constraints.
We ignore this contribution for two related reasons.
The first is that the expected SM contribution tends to be extremely uncertain depending on NS parameters that are not always easy to determine and a strong theoretical modeling of NS cooling which remains uncertain.
The second is that the temperature increases like the fourth root of the heat deposition.
This means that, unless the SM contribution to the temperature is a) known with excellent precision, and b) is extremely close to the measured temperature, the change in the constraint on new physics is marginal at best.
To err on the side of caution, we simply consider the SM contribution to the NS temperature at any epoch to be zero.

We also note that a fairly high degree of computational precision throughout many aspects of the calculation is important.
Simplistic approximations or loss of precision can modify the results at a significant level.

One final point: we have adopted a very minimal model of an ALP which interacts, at the leading order, only with muons.  However, typical models can include other interactions and states.  Such setups could, in principle, have  enhanced  detection prospects for the ash cloud, either through NS heating or the gamma ray flux, discussed in this work.  For example, if there are new long range forces that contribute to keeping the ALP cloud bound to the star, we may expect stronger signals.  We will not consider such variants of our scenario further here, however they can provide potentially interesting directions for future work.

\section{Conclusions}

In this work, we examined how CCSNs combined with NS observations can constrain a minimal ALP whose dominant coupling is to muons.  The ALP also couples to photons, via a 1-loop process.  Unlike conventional investigations that focus on excessive ALP emission -- which can lead to over-cooling and extinction of the SN explosion -- we considered the largely ignored possibility of emitted ALPs that become gravitationally bound to the remnant NS.  These are generically slow moving particles, in the $\sim 100$~MeV mass range, which cannot escape the strong gravitational pull of the NS, forming what we dubbed an ALP ash cloud,  around the star. We considered two possible signals of the  gravitationally bound ALPS: {\it(i)} reheating the NS over time by getting reabsorbed in muon-ALP scattering processes, and {\it (ii)} gradual ALP decay into photons leading to a gamma ray flux.
Despite the fact that the phenomenology of this scenario is fairly involved, the model is not: the same underlying physics that leads to an observable signature, reheating or gamma rays, also produces the ALPs.

In the case of type {\it (i)} signals, we found that in the above mass range the NS can be heated to temperatures reaching $\sim 10^6$~K, over thousands of years, after which the ash cloud gets depleted via reabsorption.  The typical achievable temperatures can, assuming certain CCSN models, lead to constrained ALP parameters $g_{\mu a}\sim$few$\times10^{-13}$ GeV$^{-1}$, about 4 orders of magnitude below the existing cooling bounds on ALP-muon coupling $g_{\mu a}\lesssim 10^{-8}$~GeV$^{-1}$, given the currently known population of NSs.  The region of parameters probed in our work is limited, partly due to the imprecise knowledge of the thermal evolution of the remnant NS after the CCSN and significant uncertainty in NS age estimations.  However, if these obstacles can be overcome, or if a new population of cold NSs is observed, a broader portion of the parameter space can be probed.

Regarding type {\it (ii)} signals, the flux of gamma rays from the ALP ash cloud around an NS would have a distinct flat spectral signature.  However, this flux is below currently observable levels (requiring a star closer than $\sim 1$~kpc and not much older than $\ord{\rm 10~yr}$, for which no CCSN counterpart is known to exist).  This is assuming a coupling in the range $g_{\mu a}\gtrsim 10^{-12}$~GeV$^{-1}$; much larger couplings lead to rapid decays before the remnant star could become observable in the aftermath of the CCSN, and smaller couplings generally suppress the ALP cloud production.

We point out that future temperature measurements of the NS from SN1987A could significantly improve our ability to probe such models, as can measurements of other young NSs with only upper limits on their temperature.

\section*{Acknowledgements}  
The work of H.D.~and P.B.D.~is supported by the US Department of Energy under Grant Contract DE-SC0012704.
J.~H.~Z.~is supported by the National Science Centre, Poland (research grant No.~2021/42/E/ST2/00031).

\vskip0.25cm

Digital data related to this work will be included as ancillary files upon submission to the arXiv. 

\bibliography{main}

\end{document}